\documentclass[12pt]{article}
\usepackage{float}
\usepackage{amsmath}
\usepackage{amsfonts}
\usepackage{amssymb}
\usepackage{enumitem}
\usepackage{geometry}
\usepackage{graphicx}
\usepackage{booktabs}
\usepackage{caption}
\usepackage{amsthm}
\newtheorem{theorem}{Theorem}
\newtheorem{proposition}{Proposition}
\newtheorem{corollary}{Corollary}

\newtheorem{lemma}{Lemma}
\newtheorem{definition}{Definition}
\usepackage{tabularx}
\usepackage{array}
\newtheorem*{assumpOne}{Assumption 1}
\newtheorem*{assumpTwo}{Assumption 2}
\newtheorem*{assumpThree}{Assumption 3}
\newtheorem*{assumpFour}{Assumption 4}
\DeclareMathOperator{\diag}{diag}
\usepackage{setspace}
\usepackage[authoryear]{natbib}
\usepackage[colorlinks,linkcolor=blue,anchorcolor=blue,citecolor=blue,urlcolor=blue]{hyperref}
\hypersetup{pdftitle={Proxy VARs with Cross-Shock Leakage},
            pdfauthor={Neville Francis, Peter Reinhard Hansen, Chen Tong}}

\title{Proxy VARs with Cross-Shock Leakage}

\author{\textbf{Neville Francis}$^{\mathsection}$$\quad$\textbf{Peter Reinhard Hansen}$^{\mathsection\ast}$$\quad$\textbf{Chen Tong}$^{\ddagger}$
\vspace{0.2cm}\\
$^{\mathsection}${\normalsize\emph{Department of Economics, University of North Carolina at Chapel Hill,}}\\
{\normalsize\emph{Chapel Hill, NC 27599, USA}}\\
{\normalsize nfrancis@unc.edu $\quad$ hansen@unc.edu}\vspace{0.2cm}\\
{\normalsize$^{\ddagger}$}{\normalsize\emph{School of Economics, Xiamen University, Xiamen 361005, China}} \\
{\normalsize tongchen@xmu.edu.cn}\vspace{0.2cm}\\
{\normalsize$^{\ast}$Corresponding author} }
\date{\footnotesize December 2026\vspace{-1cm}}

\newtheorem*{assumpFive}{Assumption 5}
\newtheorem*{assumpSix}{Assumption 6}
\begin{document}
\maketitle
\begin{abstract}\singlespacing
In proxy VARs, the instruments for different structural shocks are often constructed from the same source, or are measures of policies that are decided jointly. We study identification when instruments for one shock may be correlated with other shocks of interest. If instruments are noisy measures of the shocks given the same information, then the relative size of this cross-shock leakage is determined by how much information is available about each shock. Joint policy choice and the weights in our estimator give the same class of restrictions. The responses to a given policy mix can be estimated without separating the shocks, and we characterize when a partial specification of the mix suffices. Under symmetric leakage, a corporate income tax shock has a larger estimated impact on U.S.\ real GDP than a personal income tax shock. The ranking is reversed if we cut one tax rate and hold the other fixed.
\end{abstract}

\par

\clearpage{}
\section{Introduction}\label{sec:intro}

External instruments, or proxies, are widely used to identify structural shocks in vector autoregressions (VARs). To identify a single shock, it is common to assume that the proxy is correlated with this shock and uncorrelated with all other shocks. The second requirement is restrictive when there are several shocks of interest, because the proxies for these shocks are often constructed from the same source, or are measures of policies that are decided jointly. If the proxies are constructed from the same source, each of them can reflect information about several shocks. If the policies are decided jointly, a shock to one policy can also affect the choice of the others. The two narrative tax proxies of \citet{MertensRavn:2013}, one for personal and one for corporate income taxes, are based on the same legislative documents, and a monetary policy announcement can contain news about both the current policy rate and its future path, as in \citet{Lakdawala:2019}. Using one proxy at a time, \citet{StockWatson:2012} find an average absolute correlation of $0.73$ between their estimates of the uncertainty shock and those of the liquidity and financial risk shock. We use the term \emph{cross-shock leakage} when a proxy for one shock of interest is correlated with another, which is likely to be the case in practice.

In this paper, we study two questions.\footnote{This paper and our companion paper on conventional structural VARs, \citet{FrancisHansenTong:OASIS}, supersede an earlier combined manuscript (arXiv:2512.17005, NBER Working Paper 34623).} The first is what we can learn about the individual shocks when leakage cannot be ruled out. The second is when the individual shocks are needed to answer an economic question. Whether we need to separate the shocks depends on what we wish to estimate. We show that the restriction used to separate the shocks affects the response to a shock only through its \emph{policy mix}, i.e., the changes in the policy variables that the shock causes on impact. If the question concerns a given change in the policy variables, such as a cut in one tax rate with the other unchanged, the shocks need not be separated. If the question concerns an individual shock, they must be separated, and we show that the way the proxies are constructed can help us choose the restriction.

The tax application illustrates why the distinction matters. Suppose that we separate the two tax shocks by symmetric leakage, defined below, and normalize each shock to lower its own tax rate by one percentage point. The estimated impact response of real GDP is larger for the corporate income tax shock, $0.72$ percent, than for the personal income tax shock, $0.45$ percent. If we instead cut one tax rate by one percentage point and hold the other fixed, the ranking is reversed. The estimates are $0.50$ percent for the corporate and $1.59$ percent for the personal income tax cut. The data, the VAR, the proxies, and the decomposition of the shocks are the same in both comparisons. The ranking changes because the personal income tax shock is associated with an increase in the corporate rate of $2.25$ percentage points. Under the recursive restriction of \citet{MertensRavn:2013} this increase is only $0.35$ percentage points, and the estimated response to the personal income tax shock is $1.41$ percent. The associated change in the corporate rate accounts for the entire difference between $1.41$ and $0.45$ percent.

To see what is needed to separate the shocks, consider an invertible structural VAR with two proxies, $z_1$ and $z_2$, for two structural shocks, $u_1$ and $u_2$. Let $\Phi$ be the $2\times 2$ matrix with elements $\Phi_{ij}=\operatorname{cov}(z_i,u_j)$. Suppose that the structural shocks are mutually uncorrelated with unit variance and that the proxies are uncorrelated with the remaining shocks. The linear projections of the proxies on the VAR innovations then have covariance matrix $\Phi\Phi^\prime$. Thus, we have three equations in the four elements of $\Phi$. If $\Phi$ is nonsingular, setting either off-diagonal element to zero identifies the two shocks up to sign. Setting both to zero implies that the two projections, but not necessarily the proxies themselves, are uncorrelated. This is a testable restriction; see also \citet{BrunsLutkepohlMcNeil:2025}. For $\Phi_{ii}>0$, we measure leakage by $s_{ij}=\Phi_{ij}/\Phi_{ii}$, the loading of proxy $i$ on shock $j$ relative to its loading on shock $i$.

Our first contribution is to show how the construction of the proxies restricts leakage. Suppose that the proxies are noisy measurements of the best predictors of their respective shocks given a common information set $\mathcal{I}$. Let $\Gamma_{ii}=\operatorname{var}\{\mathbb{E}[u_i|\mathcal{I}]\}$ denote the fraction of the variance of shock $i$ explained by the information in $\mathcal{I}$. We show that
\[
\Gamma_{ii}s_{ij}=\Gamma_{jj}s_{ji}.
\]
Thus, leakage is reciprocal and is symmetric if the information set is equally informative about the shocks. This gives an economic interpretation to a parameter that the second moments leave unidentified. With two shocks and nonzero leakage, $s_{21}/s_{12}=\Gamma_{11}/\Gamma_{22}$. Hence, to determine the ratio of the leakage coefficients, it suffices to specify how much information is available about one shock relative to the other. The two narrative tax proxies, for instance, are constructed from the same legislative documents using the same classification procedure. Our benchmark is that these documents are equally informative about the two tax shocks. Importantly, this does not require the proxies to be equally correlated with their respective shocks, because the correlations also depend on measurement error. We can also ask how much the ratio would have to change to reverse a conclusion. Of the two tax shocks, the personal income tax shock has the larger estimated impact on GDP only if the legislative record is more than three times as informative about this shock as about the corporate income tax shock. In general, we use a symmetric positive definite leakage matrix, $S=(s_{ij})$, as a benchmark, which amounts to $s_{12}=s_{21}$ and $|s_{12}|<1$ when there are two shocks of interest.

Leakage is also reciprocal if the proxies measure policies that are chosen jointly, even when each policy is measured without error. Suppose that the policymaker weighs the benefits of the policies against a cost, e.g., budgetary or political, that depends on all of them. The inverse Hessian of this cost function then takes the place of the covariance matrix of the predictors. We show that the two economic models give the same class of leakage matrices, and that this is precisely the class selected by our estimator as we vary its weights. The estimator maximizes a weighted sum of the correlations between the proxies and their respective shocks. This is an orthogonal Procrustes problem, as in \citet{GarchiCasalZimic:2023}. With two shocks and one proxy per shock, their normalization gives our symmetric solution. Our result shows what each choice of weights assumes about leakage. For two shocks, to choose the relative weight is to specify how much information is available about one shock relative to the other. The decompositions that can be obtained in this way form a subset of dimension at most $r-1$ of the identified set for $r$ shocks, which has dimension $r(r-1)/2$. With two shocks and correlated projections, the subset is an arc with the two recursive orderings of the proxies as limiting cases. An alternative to selecting one of these decompositions is to impose weaker restrictions and conduct inference over all the rotations that satisfy them. \citet{GiacominiKitagawaRead:2022} take this approach for the two tax proxies using robust Bayesian methods. They restrict the correlation of each proxy with its own tax shock to be at least as large as its correlation with the other tax shock. For related restrictions on proxy quality, see \citet{HuangNeri:2026}.

Our second contribution is to show when the shocks need not be separated. Suppose that the matrix of impact responses of $r$ policy variables to $r$ target shocks is nonsingular, and consider a given change in the policy variables on impact. The responses to this change, on impact and at all later horizons, are the same for every rotation. The rotation only determines how much of the change we attribute to each shock. We specify the policy variables only on impact, and they evolve as implied by the VAR thereafter. The impact responses of the nonpolicy variables follow from the two-stage least squares coefficients in \citet[eq.~7]{MertensRavn:2013}, and for $r=1$ the response at any horizon is the relative impulse response in \citet{StockWatson:2018}. We show that the response to an individual shock, at every horizon, is the response to its policy mix. A complete specification of the policy changes can therefore make it unnecessary to separate the shocks. Conversely, even if the individual shocks are known, it need not be sufficient to specify only some of the policy changes. We give a necessary and sufficient condition under which such a partial specification determines the response of interest. If the condition fails, the response can take any real value, even for a given decomposition of the shocks. For policy counterfactuals expressed as combinations of structural shocks, see \citet{MertensMontielOlea:2018} and \citet{McKayWolf:2023}.

Our third contribution is to derive testable implications. With one proxy per shock we can test the hypothesis of no leakage, which we do not reject in the tax application ($p=0.65$). With several proxies for the same shock we can test whether their loadings are proportional. We reject proportional loadings for the two uncertainty proxies of \citet{StockWatson:2012}, but not for their oil or fiscal policy proxies. We also consider inference for the response to a given change in the policy variables. This response is the same for every rotation, but it is imprecisely estimated if the proxies are informative about only one linear combination of the policy variables. In the tax application, we reject the hypothesis that neither tax cut affects GDP on impact, yet the joint $95\%$ Anderson--Rubin confidence set places no bound on the response to either tax cut with the other rate held fixed. Omitting the two narrative observations attributed to the Tax Reform Act of 1986 and recentering the proxies changes the estimate for the personal income tax cut from $1.59$ to $-0.55$ percent. The rankings of the two tax cuts above are therefore rankings of point estimates.

After an illustration with two policy variables in Section~\ref{sec:taxexample}, we present the measurement model in Section~\ref{sec:model} and the identification results in Section~\ref{sec:identification}. Sections~\ref{sec:objective}--\ref{sec:ProxyApplications} discuss estimation and inference, testable implications, and empirical results, respectively. Section~\ref{sec:conclusion} concludes.

\section{An Illustration with Two Policy Variables}\label{sec:taxexample}

Before presenting the general theoretical framework, we consider the simplest variant of the problem, with two policy variables, two shocks, and one proxy for each shock. We can estimate the response to a change in one policy variable, holding the other fixed on impact, without separating the two shocks. The response to an individual shock is a linear combination of these two responses, with coefficients given by its policy mix. Thus, two restrictions give different responses to a shock with the same normalization only because they associate it with different policy mixes. The same result holds for any number of shocks and at every horizon (Section~\ref{sec:invariance}).

We use the VAR and the two narrative tax proxies of \citet{MertensRavn:2013}, described in Section~\ref{sec:MRempirical}. The two policy variables are the average personal income (PI) and corporate income (CI) tax rates, and the outcome variables are real GDP and federal debt. In panel~A of Table~\ref{tab:tax_impact}, the PI tax rate falls by one percentage point on impact in all four cases. The rows differ in the change in the CI tax rate, reported in the first column. In panel~B the roles of the two tax rates are reversed.

The first row of each panel gives the estimates of \citet{MertensRavn:2013}, who use a different recursive ordering of the cyclically adjusted tax-rate innovations for each shock. In the second row we identify each shock using its own proxy alone. In both cases the two panels use different rotations. In the third row we impose symmetric leakage and use the same rotation in both panels. The last row gives the response to a cut in one tax rate with the other rate held fixed on impact.

\begin{table}[!htbp]
    \caption{Impact Responses to a One-Percentage-Point Tax Cut}
    \label{tab:tax_impact}
    \centering
    \begin{tabular*}{\textwidth}{@{\extracolsep{\fill}}l ccc@{}}
        \toprule
        & Other tax rate & GDP & Debt \\
        \midrule
        \multicolumn{4}{@{}l}{\textit{A. Personal income tax cut}} \\
        Published & $+0.355$ & $1.407$ & $0.581$ \\
        & $[-1.83,2.88]$ & $[0.29,3.23]$ & $[0.29,1.55]$ \\
        Own proxy & $+1.508$ & $0.828$ & $0.531$ \\
        & $[-1.77,3.35]$ & $[-0.67,1.83]$ & $[0.16,1.36]$ \\
        Symmetric leakage & $+2.254$ & $0.452$ & $0.499$ \\
        & $[-0.93,4.86]$ & $[-0.85,1.56]$ & $[-0.03,1.23]$ \\
        Other rate fixed & $0$ & $1.586$ & $0.597$ \\
        &  & $[-0.88,7.41]$ & $[-0.84,1.58]$ \\
        \addlinespace
        \multicolumn{4}{@{}l}{\textit{B. Corporate income tax cut}} \\
        Published & $+0.055$ & $0.415$ & $0.010$ \\
        & $[-0.22,0.23]$ & $[0.07,0.97]$ & $[-0.18,0.41]$ \\
        Own proxy & $-0.282$ & $0.951$ & $0.212$ \\
        & $[-0.89,-0.05]$ & $[0.25,3.65]$ & $[-0.33,0.56]$ \\
        Symmetric leakage & $-0.139$ & $0.723$ & $0.126$ \\
        & $[-0.40,0.06]$ & $[0.01,3.31]$ & $[-0.59,0.41]$ \\
        Other rate fixed & $0$ & $0.503$ & $0.043$ \\
        &  & $[0.05,2.46]$ & $[-0.55,0.24]$ \\
        \bottomrule
    \end{tabular*}
    \begin{minipage}{\textwidth}
    \vspace{0.5em}
    \footnotesize\textit{Notes:} Impact responses to a cut of one percentage point in the average personal income (PI) tax rate (panel A) or corporate income (CI) tax rate (panel B). ``Other tax rate'' is the change in the CI rate (panel A) or the PI rate (panel B), in percentage points. GDP and Debt are the responses of real GDP and federal debt, in percent. The first three rows of each panel give the named tax shock under the restriction of \citet{MertensRavn:2013}, the own-proxy restriction, and symmetric leakage. The first two use a different rotation in each panel. The last row holds the other tax rate fixed on impact. Brackets contain $68\%$ Hall intervals from the moving-block bootstrap, $10{,}000$ replications with block length equal to $19$.
    \end{minipage}
\end{table}

Consider the last row of each panel. With the other tax rate held fixed, the estimated increase in real GDP on impact is $\hat\gamma_{\mathrm{PI}}=1.586$ percent for a one-point cut in the PI rate and $\hat\gamma_{\mathrm{CI}}=0.503$ percent for a one-point cut in the CI rate. Both estimates follow from the two-stage least squares coefficients in \citet[eq.~7]{MertensRavn:2013} and can be obtained without separating the two tax shocks.

Suppose now that the one-point cut in the PI rate is accompanied by an increase of $\Delta_{\mathrm{CI}}$ percentage points in the CI rate. By linearity, the estimated impact response of GDP, in percent, is
\begin{equation}\label{eq:taxmix}
\hat\gamma_{\mathrm{PI}}-\Delta_{\mathrm{CI}}\hat\gamma_{\mathrm{CI}}=1.586-0.503\Delta_{\mathrm{CI}}.
\end{equation}
Substituting $0.355$, $1.508$, and $2.254$ for $\Delta_{\mathrm{CI}}$ gives, up to rounding, the first three GDP responses in panel~A. In particular, the larger increase in the CI rate under symmetric leakage accounts for the entire difference between the published and symmetric estimates,
\[
1.407-0.452=0.955\simeq (2.254-0.355)\times 0.503.
\]
For federal debt, the counterpart of $\hat\gamma_{\mathrm{CI}}$ is only $0.043$, such that the same change in the tax mix accounts for a difference of $0.082$ percentage points.

In panel~B, the corporate tax cut under symmetric leakage is accompanied by a \emph{reduction} in the PI rate of $0.139$ points. Hence the estimated increase in GDP is $0.503+0.139\times 1.586\simeq 0.723$ percent.

The distinction between a tax shock and a tax cut also matters for the ranking of the two taxes. Under symmetric leakage, the estimated impact response of GDP is larger for the corporate income tax shock than for the personal income tax shock, $0.723$ versus $0.452$ percent. Holding the other tax rate fixed reverses the ranking, with estimated responses of $0.503$ and $1.586$ percent, respectively. The decomposition of the shocks is the same in both comparisons. The ranking is reversed because each tax shock changes both tax rates, whereas only one tax rate changes in the last row of each panel.

The identifying restriction enters~(\ref{eq:taxmix}) only through $\Delta_{\mathrm{CI}}$. Once the changes in both tax rates are specified, the response is the same for every rotation of the two shocks. The general results are given in Proposition~\ref{prop:invariance} and~(\ref{eq:decomp}).

The first and last rows of panel~A can both be obtained from any rotation of the two shocks, and they differ only in what is held fixed. The recursive restriction of \citet{MertensRavn:2013} leaves the \emph{cyclically adjusted} CI rate unchanged on impact, whereas the last row holds the \emph{observed} CI rate fixed. The coefficients of the cyclical adjustment are identified before the two shocks are separated. Thus, we can recover the published estimate of $1.407$ percent from the symmetric decomposition by combining the two shocks such that the PI rate falls by one point and the cyclically adjusted CI rate is unchanged. Interchanging the roles of the two rates gives the published estimate of $0.415$ percent in panel~B.

Although the published estimate of the GDP response to the personal income tax shock is more than three times the symmetric estimate, the $90\%$ bootstrap interval for their difference includes zero. The responses with the other tax rate held fixed are also imprecisely estimated, as we discuss in Section~\ref{sec:MRempirical}.

\section{A Structural Measurement Model for Proxies}\label{sec:model}\label{sec:setup}

We now present a general measurement model, in which we separate the shocks by restrictions on the covariances between the proxies and the structural shocks. In contrast, the recursive restriction of \citet{MertensRavn:2013} is imposed on the cyclically adjusted tax-rate innovations.

Let $\varepsilon\in\mathbb{R}^n$ denote the vector of reduced-form innovations, with $\Sigma_{\varepsilon\varepsilon}=\operatorname{var}(\varepsilon)\succ0$. We suppress the time subscript. In an invertible structural VAR, a vector of $r\le n$ orthonormal shocks can be written as $\boldsymbol{a}^\prime\varepsilon$, where
\[
\boldsymbol{a}\in\mathcal{A}_r=\{\boldsymbol{a}\in\mathbb{R}^{n\times r}:\boldsymbol{a}^\prime\Sigma_{\varepsilon\varepsilon}\boldsymbol{a}=I_r\}.
\]
We write $u=\boldsymbol{a}_0^\prime\varepsilon$ for the $r$ target shocks and $v=\boldsymbol{b}_0^\prime\varepsilon$ for the $n-r$ auxiliary shocks, where $A_0=(\boldsymbol{a}_0,\boldsymbol{b}_0)$ satisfies $A_0^\prime\Sigma_{\varepsilon\varepsilon}A_0=I_n$.

\subsection{One proxy per shock}\label{sec:projection}\label{sec:leakage}

Let $Z$ collect the proxies. We first consider the case $Z=z=(z_1,\ldots,z_r)^\prime$, where $z_i$ is a proxy for $u_i$. The following assumption and lemma also apply when there are several proxies for the same shock.

\begin{assumpOne}[Exclusion of auxiliary shocks]
$\operatorname{cov}(Z,v)=\mathbf{0}$.
\end{assumpOne}

\noindent Assumption~1 places no restriction on the covariances between the proxies and the other target shocks. In the tax application, for instance, both narrative series may be correlated with both tax shocks. With one proxy per shock, Assumption~1 has no testable implication for the second moments (Section~\ref{sec:ranktest}).

\begin{lemma}[Linear projection representation]\label{lem:LinProject}
Under Assumption~1,
\[
Z=\mu_Z+\boldsymbol{\Phi}u+\eta,\qquad
\mu_Z=\mathbb{E}[Z],\qquad \boldsymbol{\Phi}=\operatorname{cov}(Z,u),
\]
where $\mathbb{E}[\eta]=\mathbf{0}$ and $\mathbb{E}[\eta\varepsilon^\prime]=\mathbf{0}$. Moreover,
\[
\Sigma_{Z\varepsilon}=\boldsymbol{\Phi}\boldsymbol{a}_0^\prime\Sigma_{\varepsilon\varepsilon},\qquad
\Sigma_{Z\varepsilon}\Sigma_{\varepsilon\varepsilon}^{-1}\Sigma_{\varepsilon Z}
=\boldsymbol{\Phi}\boldsymbol{\Phi}^\prime.
\]
\end{lemma}

\noindent With one proxy per shock the \emph{signal matrix} $\Phi=\operatorname{cov}(z,u)$ is $r\times r$. A nonzero off-diagonal element of $\Phi$ represents \emph{leakage}. Correlated projection errors can give rise to correlated proxies even when $\Phi$ is diagonal. \citet{AngeliniCaggianoCastelnuovoFanelli2023} study the sensitivity of the estimated tax multiplier to the assumption that a nonfiscal proxy is uncorrelated with the tax shock.

\begin{definition}[Leakage matrix]\label{def:dominance}
Suppose that $\Phi_{ii}>0$ for all $i$. We define the \emph{leakage matrix} $S=(s_{ij})$ by $s_{ii}=1$ and $s_{ij}=\Phi_{ij}/\Phi_{ii}$ for $i\ne j$.
\end{definition}

\noindent If $\Phi_{ii}\ne0$, we can choose the sign of $u_i$ such that $\Phi_{ii}>0$. With this normalization the measurement equation for proxy $i$ is
\[
z_i-\mu_{z_i}=\Phi_{ii}\left(u_i+\sum_{j\ne i}s_{ij}u_j\right)+\eta_i.
\]
The relative loading $s_{ij}$ is invariant to a positive rescaling of $z_i$. In the tax example, $s_{\mathrm{CI,PI}}$ is the relative loading of the corporate tax \emph{proxy} on the PI shock. It should not be confused with $\Delta_{\mathrm{CI}}$ in~(\ref{eq:taxmix}), which is the change in the corporate tax \emph{rate}. We say that proxy $i$ satisfies \emph{target dominance} if it loads more heavily, in absolute value, on $u_i$ than on any other target shock, i.e., if $|s_{ij}|<1$ for all $j\ne i$.

\subsection{Proxies constructed from a common information set}\label{sec:symmdefense1}\label{sec:latentsource}

Proxies for different shocks are often constructed from the same information, such as the legislative documents used for the two tax proxies. To see what this may imply for $S$, suppose that proxy $i$ measures a scalar $m_i$,
\begin{equation}\label{eq:latentsource}
z_i=\mu_{z_i}+g_i m_i+e_i,\qquad g_i>0,
\end{equation}
where $m_i$ and $e_i$ have mean zero, $\operatorname{cov}(m_i,v)=\mathbf{0}$, and $e_i$ is uncorrelated with all structural shocks. The sign of $g_i$ is a normalization, since we can replace $z_i$ by $-z_i$. Let $m=(m_1,\ldots,m_r)^\prime$, $K=\operatorname{cov}(m,u)$, and $D_K=\diag(K_{11},\ldots,K_{rr})$, with $K_{ii}>0$. It follows that
\begin{equation}\label{eq:latentPhi}
\Phi_{ij}=g_i K_{ij},\qquad s_{ij}=\frac{K_{ij}}{K_{ii}},\qquad S=D_K^{-1}K.
\end{equation}
Since $g_i>0$ and $K_{ii}>0$, each proxy is positively correlated with its target shock, as required in Definition~\ref{def:dominance}. The scale $g_i$ cancels in the ratio. The measurement error $e_i$ need not coincide with the projection error $\eta_i$, since $\eta_i=e_i+g_i(m_i-\sum_{j=1}^r K_{ij}u_j)$.

Let $\mathcal{I}$ denote the common information set. Suppose that each proxy measures the best predictor of its target shock given $\mathcal{I}$,
\begin{equation}\label{eq:predictor}
m_i=\mathbb{E}[u_i|\mathcal{I}]=\operatorname*{argmin}_{h\in L^2(\mathcal{I})}\mathbb{E}[(u_i-h)^2].
\end{equation}
Let $\Gamma=\operatorname{var}(m)$. Since $\operatorname{var}(u_i)=1$, $\Gamma_{ii}$ is the fraction of the variance of $u_i$ explained by the information in $\mathcal{I}$. We call this the \emph{informativeness} of $\mathcal{I}$ about shock $i$.

\begin{theorem}[Reciprocal leakage]\label{thm:extraction}
Let $m$ in~(\ref{eq:latentsource}) be given by~(\ref{eq:predictor}), with $\mathbb{E}[v|\mathcal{I}]=\mathbf{0}$ and $\Gamma\succ0$.
\begin{enumerate}[label=\textup{(\roman*)},leftmargin=2.4em]
\item $K=\Gamma$, such that $S=D_\Gamma^{-1}\Gamma$ with $D_\Gamma=\diag(\Gamma_{11},\ldots,\Gamma_{rr})$ and $0<\Gamma_{ii}\le1$.
\item For $i\ne j$,
\[
\Gamma_{ii}s_{ij}=\Gamma_{jj}s_{ji}=\Gamma_{ij},\qquad
s_{ij}s_{ji}=\operatorname{corr}(m_i,m_j)^2<1.
\]
\end{enumerate}
\end{theorem}

\noindent Since all predictors are based on the same information set, the prediction error $u_j-m_j$ is orthogonal to \emph{every} $m_i$. Hence $\operatorname{cov}(m_i,u_j)=\operatorname{cov}(m_i,m_j)$. Leakage is therefore reciprocal. The coefficients $s_{ij}$ and $s_{ji}$ are either both zero or of the same sign. When nonzero, they are equal if and only if $\mathcal{I}$ is equally informative about the two shocks.

For two shocks with nonzero leakage,
\begin{equation}\label{eq:informratio}
\frac{\Gamma_{11}}{\Gamma_{22}}=\frac{s_{21}}{s_{12}}.
\end{equation}
For instance, if the legislative record is three times as informative about the PI shock as about the CI shock, $s_{\mathrm{CI,PI}}=3s_{\mathrm{PI,CI}}$. If both leakage coefficients are zero, they provide no information about the ratio $\Gamma_{11}/\Gamma_{22}$.

\subsection{Proxies for policies that are chosen jointly}\label{sec:jointpolicy}

Leakage can also arise when each policy variable is measured without error, because the policies are chosen jointly. Let $u_i$ be a shock to the marginal benefit of policy $i$ and let $C(x)$ denote the policymaker's cost, e.g., budgetary or political, of the policy vector $x$. Consider the choice
\begin{equation}\label{eq:bundling}
x(u)=\underset{\tilde x}{\operatorname{argmax}}\{u^\prime\tilde x-C(\tilde x)\},
\end{equation}
where $C$ is twice continuously differentiable and strictly convex. Let $x_0=x(0)$ be an interior solution with $\nabla^2 C(x_0)\succ0$, and let $J$ denote the Jacobian of $x(u)$ at $u=\mathbf{0}$. Suppose that the proxies measure the policy variables, such that $m=Ju$ in~(\ref{eq:latentsource}). This is exact for quadratic $C$ and a first-order approximation otherwise.

\begin{proposition}[Joint policy choice]\label{prop:jointpolicy}
Under~(\ref{eq:latentsource}) and~(\ref{eq:bundling}), with $m=Ju$, we have $K=J=[\nabla^2 C(x_0)]^{-1}$, such that $S=D_J^{-1}J$ with $D_J=\diag(J_{11},\ldots,J_{rr})$. For $i\ne j$,
\[
J_{ii}s_{ij}=J_{jj}s_{ji}=J_{ij}.
\]
\end{proposition}

\noindent Leakage is reciprocal as in Theorem~\ref{thm:extraction}, with the own response $J_{ii}$ in place of the informativeness $\Gamma_{ii}$. If $J_{ij}\ne0$, a change in the marginal benefit of policy $j$ affects the choice of policy $i$. For two policies, $J_{12}$ has the opposite sign of the cross derivative of $C$. Thus, leakage is positive if a change in one policy lowers the marginal cost of the other, for instance because both can be included in the same tax bill. It is negative if a change in one policy raises the marginal cost of the other, for instance because of its effect on the budget. When nonzero, the two leakage coefficients are equal if and only if the own responses are equal.

\subsection{Several proxies per shock}\label{sec:multiple}

Suppose that we have $k_i\ge1$ proxies for $u_i$, collected in $Z_i\in\mathbb{R}^{k_i}$. Let $Z=(Z_1^\prime,\ldots,Z_r^\prime)^\prime$, $k=\sum_{i=1}^r k_i$, and partition $\boldsymbol{\Phi}$ into the $k_i\times1$ vectors $\boldsymbol{\phi}_{ij}=\operatorname{cov}(Z_i,u_j)$. We designate the first proxy in each block as its \emph{anchor}.

\begin{assumpTwo}[Anchor proxy]
For $i=1,\ldots,r$, $\boldsymbol{\phi}_{ii,1}>0$ and $\Sigma_{Z_iZ_i}$ is nonsingular.
\end{assumpTwo}
\noindent The anchor must be correlated with its target shock, whereas the sign of this correlation is only a normalization. The nonsingularity of $\Sigma_{Z_iZ_i}$ rules out redundant proxies within a block.

\begin{assumpThree}[Proportional leakage]
For $i,j=1,\ldots,r$, $\boldsymbol{\phi}_{ij}=s_{ij}\boldsymbol{\phi}_{ii}$, where $s_{ii}=1$.
\end{assumpThree}
\noindent With one proxy for $u_i$ this is simply the definition of $s_{ij}$, whereas with several proxies it restricts their relative loadings. For any composite $\bar z_i=\beta_i^\prime Z_i$ with $\operatorname{cov}(\bar z_i,u_i)\ne0$,
\[
\frac{\operatorname{cov}(\bar z_i,u_j)}{\operatorname{cov}(\bar z_i,u_i)}
=\frac{\beta_i^\prime\boldsymbol{\phi}_{ij}}{\beta_i^\prime\boldsymbol{\phi}_{ii}}=s_{ij}.
\]
Thus, the choice of $\beta_i$ can affect the strength of the composite instrument without affecting its leakage.

\begin{lemma}[Proportional leakage]\label{lem:ZieInv}
Under Assumptions~1 and~3,
\[
\Sigma_{Z_i\varepsilon}\Sigma_{\varepsilon\varepsilon}^{-1}\Sigma_{\varepsilon Z_i}
=s_{i\bullet}^2\boldsymbol{\phi}_{ii}\boldsymbol{\phi}_{ii}^\prime,\qquad
s_{i\bullet}^2=\sum_{j=1}^{r}s_{ij}^2\ge1.
\]
\end{lemma}
\noindent If Assumption~2 also holds, then $\boldsymbol{\phi}_{ii}\ne\mathbf{0}$ and the matrix on the left has rank one. When $k_i>1$ and $n>1$ this restriction is testable (Section~\ref{sec:ranktest}).

Lemma~\ref{lem:latentsource} shows how Assumption~3 arises when the proxies in block $i$ measure the same scalar $m_i$, which need not be a conditional expectation.

\begin{lemma}[Latent-source representation]\label{lem:latentsource}
Suppose that
\[
Z_i=\mu_{Z_i}+\boldsymbol{g}_i m_i+e_i,\qquad \boldsymbol{g}_i\in\mathbb{R}^{k_i},
\]
where the first element of $\boldsymbol{g}_i$ is positive, $\mathbb{E}[m_i]=0$, $\mathbb{E}[e_i]=\mathbf{0}$, $\operatorname{var}(e_i)\succ0$, and $e_i$ is uncorrelated with all structural shocks. Let $\operatorname{cov}(m,v)=\mathbf{0}$ and let $K=\operatorname{cov}(m,u)$ be nonsingular with $K_{ii}>0$.
\begin{enumerate}[label=\textup{(\roman*)},leftmargin=2.4em]
\item Assumptions~1--3 hold, with $\boldsymbol{\phi}_{ij}=K_{ij}\boldsymbol{g}_i$ and $S=D_K^{-1}K$.
\item If $K=K^\prime\succ0$, then $D_KS=S^\prime D_K=K$, and $S=S^\prime$ if and only if $K_{ii}=K_{jj}$ whenever $K_{ij}\ne0$.
\item If, in addition, $D_K=\kappa I_r$, then $S=K/\kappa$ is symmetric positive definite and $|s_{ij}|<1$ for $i\ne j$.
\end{enumerate}
\end{lemma}

\noindent Conversely, under Assumptions~1--3, if $S$ and each $\operatorname{var}(\eta_i)$ are nonsingular, we can set $m=Su$, $\boldsymbol{g}_i=\boldsymbol{\phi}_{ii}$, and $e_i=\eta_i$, where $\eta_i$ is the $i$-th block of $\eta$ in Lemma~\ref{lem:LinProject}. Then $K=S$. Thus, a single source per block accounts for proportional leakage. Reciprocity in Theorem~\ref{thm:extraction} follows from the additional assumption that the sources are best predictors given the same information.

\subsection{Restrictions on the leakage matrix}\label{sec:leakrestrictions}

The same $r\times r$ matrix $S$ describes leakage whether we have one or several proxies per shock. Classical exclusion of the other target shocks sets $S=I_r$, which is overidentifying for $r>1$ (Section~\ref{sec:idsetsub}); see, e.g., \citet[eq.~6.ii]{StockWatson:2012}. A recursive ordering of the proxies sets $s_{ij}=0$ for $i<j$. With two shocks it rules out leakage in one direction and leaves leakage in the other direction unrestricted. We use the following benchmark.

\begin{assumpFour}[Symmetric leakage]
$S$ is symmetric and positive definite.
\end{assumpFour}

\noindent For two shocks, Assumption~4 amounts to $s_{12}=s_{21}$ and $|s_{12}|<1$. To illustrate the difference between the restrictions, let $\tilde z_i$ be the linear projection of $z_i$ on the VAR innovations. By Lemma~\ref{lem:LinProject},
\[
\operatorname{cov}(\tilde z_1,\tilde z_2)=\Phi_{11}\Phi_{22}(s_{12}+s_{21}).
\]
Classical exclusion sets both terms in parentheses to zero. A recursive ordering sets one of them to zero, whereas symmetry sets them equal. For any $r$, a simultaneous relabeling of the proxies and shocks replaces $S$ by $PSP^\prime$ for a permutation matrix $P$, which preserves symmetry and positive definiteness.

The two narrative tax proxies are constructed from the same documents using the same classification procedure. Under the conditions of Theorem~\ref{thm:extraction}, Assumption~4 follows if these documents are equally informative about the two tax shocks. We use this case as our benchmark and vary the ratio in~(\ref{eq:informratio}) in Section~\ref{sec:MRempirical}. Section~\ref{sec:weightindex} relates this ratio to the weights in the estimation criterion. Equal informativeness does not require the proxies to be equally correlated with their respective shocks. These correlations are also influenced by the measurement errors in~(\ref{eq:latentsource}), which can be more important for one proxy than for the other. The measurement errors do not affect $S$, since they are uncorrelated with the shocks.

Joint policy choice, as in Section~\ref{sec:jointpolicy}, gives the same class of leakage matrices as a common information set. To see this, note first that $D_\Gamma S=\Gamma$ and $D_JS=J$ are symmetric positive definite by Theorem~\ref{thm:extraction} and Proposition~\ref{prop:jointpolicy}. Conversely, if $\Delta S$ is symmetric positive definite for some positive diagonal matrix $\Delta$, we can construct a common information set that gives rise to $S$. Choose $c>0$ such that $\Gamma=c\Delta S\preceq I_r$, and let $u=m+\xi$, where $m$ and $\xi$ are independent of one another and of $v$, with mean zero and covariance matrices $\Gamma$ and $I_r-\Gamma$, respectively. Taking $\mathcal{I}=\sigma(m)$ gives $\mathbb{E}[u|\mathcal{I}]=m$ and $D_\Gamma^{-1}\Gamma=S$. Similarly, the quadratic cost function $C(x)=\tfrac{1}{2}(x-x_0)^\prime(\Delta S)^{-1}(x-x_0)$ gives $J=\Delta S$ and $D_J^{-1}J=S$.

These constructions rationalize the leakage matrix alone. If the proxies are themselves functions of the information in $\mathcal{I}$, their second moments impose a further restriction. Let $\bar z$ collect the standardized proxies or the composite instruments and write $\bar\Phi=\operatorname{cov}(\bar z,u)$. Suppose $\Sigma_{\bar z\bar z}=\operatorname{var}(\bar z)$ is nonsingular. Then
\begin{equation}\label{eq:recordbound}
\bar\Phi^\prime\Sigma_{\bar z\bar z}^{-1}\bar\Phi\preceq\Gamma\preceq I_r.
\end{equation}
The left side is the variance of the best linear predictor of $u$ given $\bar z$. No linear combination of the shocks can be predicted better from $\bar z$ than from $\mathcal{I}$ itself. Since $\Gamma=D_\Gamma S$, the lower bound can restrict the relative informativeness of $\mathcal{I}$ about the shocks. In Section~\ref{sec:MRempirical} we report results for the tax application with and without this additional restriction.

\section{Identification by Second Moments}\label{sec:identification}\label{sec:idset}

In Section~\ref{sec:taxexample} we obtained the responses in the last row of each panel of Table~\ref{tab:tax_impact} without identifying the two tax shocks separately. In this section we first characterize the rotations of the shocks that are consistent with the second moments and then show why these responses are invariant to the rotation.

\subsection{The identified set}\label{sec:idsetsub}

With one proxy per shock, let $\bar z_i=(z_i-\mu_{z_i})/\sigma_{z_i}$. With several proxies for the same shock, let $\bar z_i$ be the composite instrument of Section~\ref{sec:baseline}, which also has unit variance. Let $\bar\Phi=\operatorname{cov}(\bar z,u)$ and let $\Theta_0=\operatorname{cov}(\varepsilon,u)=\Sigma_{\varepsilon\varepsilon}\boldsymbol{a}_0$ be the matrix of impact responses to the $r$ target shocks. By Lemma~\ref{lem:LinProject},
\[
\Sigma_{\varepsilon\bar z}=\Theta_0\bar\Phi^\prime,\qquad
H\equiv\Sigma_{\bar z\varepsilon}\Sigma_{\varepsilon\varepsilon}^{-1}\Sigma_{\varepsilon\bar z}
=\bar\Phi\bar\Phi^\prime.
\]
Thus, $H$ is the covariance matrix of the linear projections of $\bar z$ on the VAR innovations. We assume throughout this section that $\Sigma_{\varepsilon\bar z}$ has rank $r$, or equivalently that $H\succ0$.

\begin{proposition}[The identified set]\label{prop:idset}
Under Assumption~1, the signal and impact matrices consistent with the second moments are given by
\[
\bar\Phi=H^{1/2}Q,\qquad \Theta_0=NQ,\qquad
N=\Sigma_{\varepsilon\bar z}H^{-1/2},\qquad Q\in O(r),
\]
where $H^{1/2}$ is the positive definite square root of $H$ and $O(r)$ is the set of $r\times r$ orthogonal matrices. The identified set for $\bar\Phi$,
\[
\mathcal{F}(H)=\{H^{1/2}Q:Q\in O(r)\},
\]
has dimension $r(r-1)/2$.
\end{proposition}

\noindent The columns of $N$ span the space of impact responses to the target shocks. The same rotation $Q$ determines the loadings of the proxies and the impact responses of the VAR variables.

Reversing the sign of $u_i$ reverses column $i$ of both matrices. Whenever $\bar\Phi_{ii}\ne0$ for all $i$, there is a unique choice of signs such that $\bar\Phi_{ii}>0$ for all $i$. Let $\mathcal{F}_+(H)$ denote the subset of $\mathcal{F}(H)$ with positive diagonal. These are the signal matrices for which every proxy is positively correlated with its target shock. Apart from the choice of signs, this only rules out rotations for which a proxy is uncorrelated with its target shock. It does not limit the amount of leakage, and a proxy can still be more highly correlated with another target shock than with its own. Each $\bar\Phi\in\mathcal{F}_+(H)$ has the unique decomposition
\[
\bar\Phi=\Lambda_\alpha S,\qquad
\Lambda_\alpha=\diag(\alpha_1,\ldots,\alpha_r),\qquad
\alpha_i=\operatorname{corr}(\bar z_i,u_i)=\bar\Phi_{ii},
\]
where $S$ has unit diagonal. Under Assumption~3, the composites and the anchor proxies have the same leakage coefficients (Theorem~\ref{thm:OptimalBeta}).

Classical exclusion, $S=I_r$, is consistent with the moments if and only if $H$ is diagonal, which gives $r(r-1)/2$ overidentifying restrictions. A recursive ordering of the proxies selects the corresponding Cholesky factor of $H$, and Assumption~4 also selects a unique point (Section~\ref{sec:baseline}).

We call a point of $\mathcal{F}_+(H)$ \emph{admissible} if $\Delta S$ is symmetric and positive definite for some positive diagonal matrix $\Delta$. By Section~\ref{sec:leakrestrictions}, the admissible points are precisely those for which $S$ can be obtained from a common information set, with $\Delta=D_\Gamma$, or from joint policy choice, with $\Delta=D_J$. They are also precisely the points that we can select by varying the positive weights in our estimation criterion (Proposition~\ref{prop:weightindex}). The bound in~(\ref{eq:recordbound}) is an additional restriction. Since only relative weights matter, the admissible subset has dimension at most $r-1$, less than $r(r-1)/2$ for $r>2$.

\subsection{Two target shocks}\label{sec:twotargets}

Let $\rho=H_{12}/\sqrt{H_{11}H_{22}}$ denote the correlation between the two projected proxies. The identity $H=\Lambda_\alpha SS^\prime\Lambda_\alpha$ gives
\begin{equation}\label{eq:leakcurve}
\rho=\frac{s_{12}+s_{21}}{\sqrt{(1+s_{12}^2)(1+s_{21}^2)}},\qquad
\alpha_1^2=\frac{H_{11}}{1+s_{12}^2},\qquad
\alpha_2^2=\frac{H_{22}}{1+s_{21}^2}.
\end{equation}
The first equation defines a curve in $(s_{12},s_{21})$ and the other two give the signal strengths along this curve. If $\rho=0$, any $s_{12}=-s_{21}$ is consistent with the moments, but only $S=I_2$ is admissible.

\begin{proposition}[Two branches of the identified set]\label{prop:twobranch}
Let $\rho\ne0$, $\varphi=\arcsin\rho$, $x=\arctan s_{12}$, and $y=\arctan s_{21}$. The curve in~(\ref{eq:leakcurve}) has two branches:
\begin{enumerate}[label=\textup{(\roman*)},leftmargin=2.4em]
\item On the \emph{low-leakage branch}, $x+y=\varphi$ and $s_{12}s_{21}<1$. A point is admissible if and only if $s_{12}s_{21}>0$.
\item On the \emph{high-leakage branch}, $x+y=\operatorname{sign}(\rho)\pi-\varphi$ and $s_{12}s_{21}>1$. No point on this branch is admissible.
\end{enumerate}
\end{proposition}

\noindent On the high-leakage branch, $S$ has a negative eigenvalue and at least one proxy loads more heavily on the other shock than on its own. Setting $s_{12}=s_{21}=s$ in~(\ref{eq:leakcurve}) gives $\rho=2s/(1+s^2)$, with one solution on each branch,
\[
s_-=\frac{\rho}{1+\sqrt{1-\rho^2}},\qquad s_+=1/s_-.
\]
Thus, symmetry alone does not identify $S$. Positive definiteness in Assumption~4 selects $s_-$, for which $|s_-|<1$.

The admissible points form an open arc on the low-leakage branch. We index this arc by
\begin{equation}\label{eq:thetadef}
\theta=\frac{s_{21}-s_{12}}{s_{21}+s_{12}},\qquad -1<\theta<1.
\end{equation}
Since $\rho=\sin(x+y)$ and $\rho\theta=\sin(y-x)$, each point on the arc is obtained from
\[
x=\frac{\varphi-\arcsin(\rho\theta)}{2},\qquad
y=\frac{\varphi+\arcsin(\rho\theta)}{2}.
\]
Symmetric leakage corresponds to $\theta=0$. The two recursive orderings are limiting cases: $s_{12}=0$ at $\theta=1$ and $s_{21}=0$ at $\theta=-1$. Beyond these endpoints the leakage coefficients have opposite signs and $|\theta|>1$. The ratio in~(\ref{eq:thetadef}) alone does not distinguish the two branches, since it also ranges over $(-1,1)$ on the high-leakage branch.

Under the conditions of Theorem~\ref{thm:extraction}, it follows from~(\ref{eq:informratio}) that
\begin{equation}\label{eq:thetaratio}
\theta=\frac{\Gamma_{11}-\Gamma_{22}}{\Gamma_{11}+\Gamma_{22}},\qquad
\frac{\Gamma_{11}}{\Gamma_{22}}=\frac{1+\theta}{1-\theta}.
\end{equation}
In the example of Section~\ref{sec:symmdefense1}, where the legislative record is three times as informative about the PI shock as about the CI shock, we have $\theta=1/2$.

Since $x$ and $y$ have the same sign on the admissible arc and $x+y=\varphi$, we have
\[
\max\{|s_{12}|,|s_{21}|\}<\tan|\varphi|=\frac{|\rho|}{\sqrt{1-\rho^2}}.
\]
The bound is attained at both endpoints. Thus, both proxies satisfy target dominance throughout the open arc if and only if $|\rho|\le 1/\sqrt{2}$. In Section~\ref{sec:MRempirical} we estimate $\rho$ to be $0.441$, so the bound is approximately $0.49$.

\subsection{Responses to a given policy mix}\label{sec:invariance}

Let $\Psi_h$ be the moving-average coefficients of the VAR, with $\Psi_0=I_n$. The responses of the VAR variables $Y_{t+h}$ to $u_t$ are
\[
\Theta_h(\bar\Phi)=\Psi_h\Theta_0(\bar\Phi)
=\Psi_h\Sigma_{\varepsilon\bar z}(\bar\Phi^\prime)^{-1}.
\]
Suppose that we specify the impact changes in $r$ policy variables. Let $L\varepsilon_t$ denote their innovations, where the $r\times n$ matrix $L$ is identified independently of the rotation. For the observed tax rates, $L$ simply selects two elements of $\varepsilon_t$. For the cyclically adjusted rates, $L$ also contains the coefficients of the cyclical adjustment.

\begin{proposition}[Responses to joint interventions]\label{prop:invariance}
Let Assumption~1 hold and suppose that $L\Sigma_{\varepsilon\bar z}$ is nonsingular. Let $\Upsilon(\bar\Phi)=L\Theta_0(\bar\Phi)$ be the matrix of impact responses of the policy variables. Then, for every $\bar\Phi\in\mathcal{F}(H)$ and $h\ge0$,
\[
\Theta_h(\bar\Phi)\Upsilon(\bar\Phi)^{-1}
=\Psi_h\Sigma_{\varepsilon\bar z}(L\Sigma_{\varepsilon\bar z})^{-1}\equiv B_h.
\]
\end{proposition}

\noindent A change of $c\in\mathbb{R}^r$ in the policy variables on impact requires the combination of shocks $\Upsilon(\bar\Phi)^{-1}c$. This combination depends on the rotation, whereas the response $B_hc$ does not. By Proposition~\ref{prop:idset}, the same $Q$ appears in $\Theta_h=\Psi_hNQ$ and $\Upsilon=LNQ$, such that $Q$ cancels. Since $c$ only specifies the changes on impact, the responses of the policy variables for $h\ge1$ are also determined by $B_hc$.

If $L$ selects the rows $\mathcal{P}$ of $\varepsilon_t$ corresponding to the policy variables, then $L\Sigma_{\varepsilon\bar z}=[\Sigma_{\varepsilon\bar z}]_{\mathcal{P}}$. The rows of $B_0$ outside $\mathcal{P}$ are the two-stage least squares coefficients $\beta_{21}\beta_{11}^{-1}$ identified by \citet[eq.~7]{MertensRavn:2013}. For $r=1$, $B_h$ is the relative impulse response identified by a single proxy \citep{StockWatson:2018}.

Consider next the response to shock $j$, normalized to raise policy variable $j$ by one unit on impact. Let $e_j$ be the $j$-th unit vector. Provided $[\Upsilon(\bar\Phi)]_{jj}\ne0$, we have
\begin{equation}\label{eq:decomp}
\frac{\Theta_h(\bar\Phi)e_j}{[\Upsilon(\bar\Phi)]_{jj}}
=B_h c_j(\bar\Phi),\qquad
c_j(\bar\Phi)=\frac{\Upsilon(\bar\Phi)e_j}{[\Upsilon(\bar\Phi)]_{jj}}.
\end{equation}
The rotation affects the normalized response only through the policy mix $c_j(\bar\Phi)$.

For a one-point \emph{cut} in the personal income tax rate, the changes in the two observed rates are $(-1,\Delta_{\mathrm{CI}})^\prime$. The GDP row of the estimated $B_0$ is $(-1.586,-0.503)$, which gives~(\ref{eq:taxmix}). Holding the observed corporate rate fixed sets $\Delta_{\mathrm{CI}}=0$, whereas holding the cyclically adjusted corporate rate fixed implies $\Delta_{\mathrm{CI}}=0.355$ in the sample. Thus, the estimates of $1.59$ and $1.41$ percent in the last and first rows of panel~A of Table~\ref{tab:tax_impact} correspond to different interventions, each of which can be obtained from any rotation.

The distinction in~(\ref{eq:decomp}) also matters for bounds on the responses. In the tax application, the estimated GDP response to a personal income tax shock normalized to lower the personal rate by one point is bounded on the admissible arc. The full identified set contains a rotation at which the personal income tax shock has no impact on the personal rate but moves GDP. Near this rotation the normalized response is arbitrarily large in either direction (Online Appendix~\ref{oa:taxextra}).

\begin{samepage}
So far we have specified the changes in all $r$ policy variables. The following corollary gives a necessary and sufficient condition for a partial specification to determine the response of a particular variable at a given horizon.

\begin{corollary}[Partial interventions]\label{cor:partial}
Let Assumption~1 hold and let $\Pi$ be a $q\times n$ matrix, independent of the rotation, such that $\Pi\Sigma_{\varepsilon\bar z}$ has rank $q\le r$. For given $d\in\mathbb{R}^q$, consider all combinations of shocks $a\in\mathbb{R}^r$ that satisfy $\Pi\Theta_0(\bar\Phi)a=d$. The response $e_k^\prime\Theta_h(\bar\Phi)a$ is the same for every such $a$ and every $\bar\Phi\in\mathcal{F}(H)$ if and only if
\[
e_k^\prime\Psi_h\Sigma_{\varepsilon\bar z}=\lambda^\prime\Pi\Sigma_{\varepsilon\bar z}
\quad\text{for some }\lambda\in\mathbb{R}^q.
\]
In this case the response is $\lambda^\prime d$. Otherwise it can take any real value, even for a given rotation.
\end{corollary}
\end{samepage}

\noindent When $\Pi$ consists of $q$ rows of $L$, the condition is simply that the coefficients in row $k$ of $B_h$ on the remaining $r-q$ policy variables are zero. In~(\ref{eq:taxmix}) the estimated coefficient on $\Delta_{\mathrm{CI}}$ is $-0.503$. Thus, specifying the cut in the personal rate alone leaves the estimated GDP response undetermined, even if the two tax shocks are known. A complete specification of the policy changes determines the response without knowledge of the individual shocks, whereas knowledge of the shocks does not compensate for an incomplete specification.

\subsection{Invertibility and local projections}\label{sec:invertibility}

In Section~\ref{sec:model} we assumed that $u_t=\boldsymbol{a}_0^\prime\varepsilon_t$. Without invertibility for the target shocks, we can still factor $H$, but the factors need not be the loadings of the proxies on the structural shocks; see \citet{StockWatson:2018} and \citet{PlagborgMollerWolf:2021}. \citet{MirandaAgrippinoRicco:2023} give weaker conditions for identifying an individual shock.

The response to a given policy mix can also be identified without invertibility. Let $C_h$ denote the coefficient on $u_t$ in the structural moving-average representation of $Y_{t+h}$. Suppose, in addition to contemporaneous exclusion of the auxiliary shocks, that $\bar z_t$ is uncorrelated with all leads and lags of the structural shocks. Then $\operatorname{cov}(Y_{t+h},\bar z_t)=C_h\bar\Phi^\prime$, such that
\[
\operatorname{cov}(Y_{t+h},\bar z_t)
\{\operatorname{cov}(LY_t,\bar z_t)\}^{-1}
=C_h(LC_0)^{-1},
\]
provided $\bar\Phi$ and $LC_0$ are nonsingular. The left side is the population coefficient in a local projection of $Y_{t+h}$ on $LY_t$ with $\bar z_t$ as instruments \citep{StockWatson:2018}. Under invertibility, $C_h=\Psi_h\Theta_0$ and the coefficient is $B_h$. Otherwise, propagating the impact responses with the VAR coefficients need not give the structural responses at $h>0$.

\section{Estimation and Inference}\label{sec:objective}

For a given policy mix $c$, we estimate $B_hc$ in Proposition~\ref{prop:invariance} by its sample analogue, which does not depend on the rotation. In contrast, the responses to the individual shocks depend on the rotation, which is not determined by the second moments (Proposition~\ref{prop:idset}). To estimate these responses, we select the rotation that maximizes a weighted sum of the correlations between the shocks and their proxies. This is convenient because the maximizer is available in closed form and because the choice of weights amounts to a restriction on the leakage matrix. In Section~\ref{sec:baseline} we choose the weights such that leakage is symmetric, and in Section~\ref{sec:weightindex} we relate other choices of the weights to how informative a common information set is about each shock. We discuss inference in Sections~\ref{sec:asymptotics} and~\ref{sec:weakIV_sub}.

\subsection{A weighted sum of correlations}\label{sec:relevance}

Consider first the case of one proxy per shock. For given weights $w_j>0$, we choose $\boldsymbol{a}\in\mathcal{A}_r$ to maximize
\begin{equation}\label{eq:objective}
g(\boldsymbol{a})=\sum_{j=1}^r w_j\operatorname{corr}(u_j,z_j),\qquad
u=\boldsymbol{a}^\prime\varepsilon.
\end{equation}
For $r=1$, the solution is the standardized linear projection of the proxy on the VAR innovations, provided the proxy is relevant. With several shocks, the projections need not be mutually orthogonal, as we saw in Section~\ref{sec:twotargets}. The weights determine the importance we attach to each correlation when imposing orthogonality. A change in the units of the proxies or the VAR variables does not affect the resulting correlations.

Let $C_{\varepsilon\varepsilon}=\operatorname{corr}(\varepsilon)$, $C_{\varepsilon z}=\operatorname{corr}(\varepsilon,z)$, and let $\Lambda_{\sigma_\varepsilon}$ and $\Lambda_{\sigma_z}$ be the diagonal matrices of standard deviations of the innovations and the proxies, respectively. With $\Lambda_w=\diag(w_1,\ldots,w_r)$, write
\[
\Xi=C_{\varepsilon\varepsilon}^{-1/2}C_{\varepsilon z}\Lambda_w=U\Lambda_\xi V^\prime,
\qquad U^\prime U=V^\prime V=I_r,
\]
where $\Lambda_\xi=\diag(\xi_1,\ldots,\xi_r)$ contains the singular values of $\Xi$. For $\tilde{\boldsymbol a}=C_{\varepsilon\varepsilon}^{1/2}\Lambda_{\sigma_\varepsilon}\boldsymbol a$ we have $\tilde{\boldsymbol a}^\prime\tilde{\boldsymbol a}=I_r$ and $g(\boldsymbol a)=\operatorname{tr}(\tilde{\boldsymbol a}^\prime\Xi)$. Thus, we have an orthogonal Procrustes problem \citep{Schonemann:1966}. \citet{GarchiCasalZimic:2023} use the orthogonal Procrustes problem to identify proxy SVARs with several instruments. They scale each proxy such that its projection on the innovations has unit variance. With one proxy per shock this corresponds to the weights $w_i=H_{ii}^{-1/2}$. In the special case with two shocks, these weights are proportional to those that give symmetric leakage in Theorem~\ref{thm:ProxyOasisLeakage}.

\begin{theorem}[The maximizing rotation]\label{thm:ProxyVAR}
Let $\Sigma_{\varepsilon\varepsilon}\succ0$ and $w_j>0$ for all $j$. Then
\[
\boldsymbol{a}_\ast=\Lambda_{\sigma_\varepsilon}^{-1}C_{\varepsilon\varepsilon}^{-1/2}UV^\prime,\qquad
g(\boldsymbol{a}_\ast)=\max_{\boldsymbol{a}\in\mathcal{A}_r} g(\boldsymbol{a})=\sum_{j=1}^r\xi_j.
\]
If $C_{\varepsilon z}$ has rank $r$, the maximizer is unique.
\end{theorem}

\begin{corollary}[Properties of the maximizer]\label{cor:ProxyVarFOC}
Let $u^\ast=\boldsymbol{a}_\ast^\prime\varepsilon$. Under the conditions of Theorem~\ref{thm:ProxyVAR}, $\operatorname{var}(u^\ast)=I_r$ and
\begin{equation}\label{eq:GMM2pop}
\operatorname{cov}(\varepsilon-\Sigma_{\varepsilon\varepsilon}\boldsymbol{a}_\ast u^\ast,z)=\mathbf{0},\qquad
\operatorname{corr}(u^\ast,z)\Lambda_w=V\Lambda_\xi V^\prime.
\end{equation}
\end{corollary}

\noindent The first equality in~(\ref{eq:GMM2pop}) states that the residuals from projecting the innovations on $u^\ast$ are uncorrelated with the proxies. The second states that the weighted correlation matrix is symmetric and positive semidefinite. It is positive definite when $C_{\varepsilon z}$ has rank $r$, as we assume henceforth. Neither equality requires that each proxy be uncorrelated with the other target shocks.

\subsection{The rotation selected by the weights}\label{sec:singleIV}

Let $\bar z$ be the standardized proxies, $\bar\Phi=\Lambda_{\sigma_z}^{-1}\Phi$ their signal matrix, and $\bar\Phi_\ast=\operatorname{cov}(\bar z,u^\ast)$. Since $\Xi^\prime\Xi=\Lambda_w H\Lambda_w$, it follows from~(\ref{eq:GMM2pop}) that
\[
\Lambda_w\bar\Phi_\ast=V\Lambda_\xi V^\prime=(\Lambda_w H\Lambda_w)^{1/2}.
\]
Hence the signal and impact matrices selected by the weights are
\[
\bar\Phi_\ast=\Lambda_w^{-1}(\Lambda_w H\Lambda_w)^{1/2},\qquad
\Theta_0(\bar\Phi_\ast)=\Sigma_{\varepsilon\bar z}\Lambda_w(\Lambda_w H\Lambda_w)^{-1/2}.
\]
In particular, equal weights select $\bar\Phi_\ast=H^{1/2}$ and $\Theta_0(\bar\Phi_\ast)=N$, i.e., $Q=I_r$ in Proposition~\ref{prop:idset}.

\begin{theorem}[Recovery of the structural shocks]\label{thm:OASISrecoversRotation}
Under Assumption~1, with $M=\bar\Phi^\prime\Lambda_w$,
\[
\boldsymbol{a}_\ast=\boldsymbol{a}_0 O_M,\qquad O_M=M(M^\prime M)^{-1/2}.
\]
Thus, $\boldsymbol{a}_\ast=\boldsymbol{a}_0$ if and only if $M$ is symmetric and positive definite, in which case $M=V\Lambda_\xi V^\prime$.
\end{theorem}

\noindent Under classical exclusion and positive own loadings, every choice of positive weights recovers the same shocks. With leakage, Theorem~\ref{thm:OASISrecoversRotation} gives the restriction under which the orthogonal polar factor used in Theorem~\ref{thm:ProxyVAR} recovers the structural shocks; see also \citet{EmptingOzturkMaxandWagner:2026}. In particular, equal weights impose symmetry on $\bar\Phi$, whereas Assumption~4 imposes symmetry on $S=\Lambda_\alpha^{-1}\bar\Phi$.

\subsection{Composite instruments and symmetric leakage}\label{sec:baseline}

Under Assumption~3, the choice of a composite instrument $\bar z_i=\beta_i^\prime Z_i$ affects its correlation with $u_i$ but leaves the leakage coefficients unchanged. We choose
\begin{equation}\label{eq:MaxCorrObjective}
\beta_i^\ast=\underset{\beta_i^\prime\Sigma_{Z_iZ_i}\beta_i=1}{\operatorname{argmax}}
\operatorname{corr}(u_i,\beta_i^\prime Z_i),\qquad i=1,\ldots,r.
\end{equation}
Although $u_i$ is unobserved, Lemma~\ref{lem:ZieInv} gives
\[
\frac{\beta_i^\prime H_i\beta_i}{\beta_i^\prime\Sigma_{Z_iZ_i}\beta_i}
=s_{i\bullet}^2\operatorname{corr}^2(u_i,\beta_i^\prime Z_i),\qquad
H_i=\Sigma_{Z_i\varepsilon}\Sigma_{\varepsilon\varepsilon}^{-1}\Sigma_{\varepsilon Z_i}.
\]
The left side is the $R^2$ from projecting $\beta_i^\prime Z_i$ on the VAR innovations. Since $s_{i\bullet}^2$ does not depend on $\beta_i$, maximizing this $R^2$ determines $\beta_i^\ast$ up to sign and scale. This is the generalized eigenvalue problem familiar from canonical correlation analysis \citep{Hotelling:1936} and limited-information maximum likelihood \citep{AndersonRubin:1949}.

Let $\lambda_i^\ast$ be the largest eigenvalue of $G_i=\Sigma_{Z_iZ_i}^{-1/2}H_i\Sigma_{Z_iZ_i}^{-1/2}$, let $q_i^\ast$ be a corresponding unit eigenvector, and set $\tau_i=\operatorname{sign}([\Sigma_{Z_iZ_i}^{1/2}q_i^\ast]_1)$.

\begin{theorem}[Optimal composite instrument]\label{thm:OptimalBeta}
Under Assumptions~1--3,~(\ref{eq:MaxCorrObjective}) has the solution
\begin{equation}\label{eq:betaStar}
\beta_i^\ast=\tau_i\Sigma_{Z_iZ_i}^{-1/2}q_i^\ast.
\end{equation}
The composite instruments $\bar z_i=\beta_i^{\ast\prime} Z_i$ have unit variance and signal matrix $\bar\Phi=\Lambda_\alpha S$, where $\alpha_i>0$ and
\begin{equation}\label{eq:lambdaAlphaSq}
\alpha_i^2=\boldsymbol{\phi}_{ii}^\prime\Sigma_{Z_iZ_i}^{-1}\boldsymbol{\phi}_{ii},\qquad
\lambda_i^\ast=s_{i\bullet}^2\alpha_i^2.
\end{equation}
\end{theorem}

\noindent The sign $\tau_i$ is determined by the anchor proxy in Assumption~2. Equation~(\ref{eq:lambdaAlphaSq}) relates two coefficients of determination. The fraction of the variance of $\bar z_i$ explained by the VAR innovations, $\lambda_i^\ast$, is identified before we select a rotation. The fraction of the variance of $u_i$ explained by $Z_i$, $\alpha_i^2$, generally depends on the rotation.

Under Assumption~4, $H=\Lambda_\alpha S^2\Lambda_\alpha$. Hence $S$ is the positive definite square root of $\Lambda_\alpha^{-1}H\Lambda_\alpha^{-1}$. The requirement that $S$ have unit diagonal determines $\Lambda_\alpha$.

\begin{theorem}[Recovery under symmetric leakage]\label{thm:ProxyOasisLeakage}
Let Assumptions~1--4 hold and let $\bar z$ be as in Theorem~\ref{thm:OptimalBeta}. Then $\Lambda_\alpha$ is the unique positive diagonal solution to
\begin{equation}\label{eq:Lambdaalpha}
\diag\bigl([\Lambda_\alpha^{-1}H\Lambda_\alpha^{-1}]^{1/2}\bigr)=\iota,
\end{equation}
where $\iota$ is the vector of ones. Applying~(\ref{eq:objective}) to $\bar z$ with $\Lambda_w=\Lambda_\alpha^{-1}$ gives
\[
\boldsymbol{a}_\ast=\boldsymbol{a}_0,\qquad S=[\Lambda_\alpha^{-1}H\Lambda_\alpha^{-1}]^{1/2}=V\Lambda_\xi V^\prime,
\]
where $U\Lambda_\xi V^\prime$ is the singular value decomposition of $\bar\Xi=C_{\varepsilon\varepsilon}^{-1/2}C_{\varepsilon\bar z}\Lambda_w$.
\end{theorem}

\noindent We solve~(\ref{eq:Lambdaalpha}) by minimizing the strictly convex function of $y_i=-\log\alpha_i$, $i=1,\ldots,r$, given in Lemma~\ref{lem:Convex} of Appendix~\ref{app:proofs}. For two shocks no numerical optimization is needed. By~(\ref{eq:leakcurve}) and Proposition~\ref{prop:twobranch},
\[
s=\frac{\rho}{1+\sqrt{1-\rho^2}},\qquad \alpha_i^2=\frac{H_{ii}}{1+s^2},\qquad
\frac{w_2}{w_1}=\frac{\alpha_1}{\alpha_2}=\sqrt{\frac{H_{11}}{H_{22}}}.
\]
Thus, in the tax application of Section~\ref{sec:MRempirical}, symmetric leakage gives the corporate proxy $\sqrt{0.0633/0.0293}\simeq1.47$ times the weight of the personal income tax proxy.

\subsection{Weights and admissible rotations}\label{sec:weightindex}

Theorem~\ref{thm:OASISrecoversRotation} applied to the composite instruments gives $M=S^\prime\Lambda_\alpha\Lambda_w$. Thus, the condition for recovery is precisely the condition for admissibility in Section~\ref{sec:idsetsub}, with $\Delta=\Lambda_\alpha\Lambda_w$.

\begin{proposition}[Equivalent characterizations of admissibility]\label{prop:weightindex}
Let Assumptions~1--3 hold and let $H\succ0$.
\begin{enumerate}[label=\textup{(\roman*)},leftmargin=2.4em]
\item For $\bar\Phi=\Lambda_\alpha S\in\mathcal{F}_+(H)$ the following statements are equivalent.
\begin{enumerate}[label=\textup{(\alph*)},leftmargin=2em]
\item $\Delta S$ is symmetric and positive definite for some positive diagonal matrix $\Delta$.
\item $S$ is the leakage matrix for a common information set, as in Theorem~\ref{thm:extraction}.
\item $S$ is the leakage matrix for joint policy choice, as in Proposition~\ref{prop:jointpolicy}.
\item $\bar\Phi=\bar\Phi_\ast$ for some positive weights.
\end{enumerate}
The weights in \textup{(d)} are $\Lambda_w=\Lambda_\alpha^{-1}\Delta$. They are unique up to scale if $S$ is irreducible.
\item For $r=2$ and $H_{12}\ne0$, the weight ratio $t=w_2/w_1$ selects the point
\[
\theta(t)=\frac{H_{11}-t^2H_{22}}{H_{11}+2t\sqrt{\det H}+t^2H_{22}}.
\]
As $t$ increases from zero to infinity, $\theta(t)$ decreases strictly from $1$ to $-1$. If $H_{12}=0$, every $t>0$ selects $S=I_2$.
\end{enumerate}
\end{proposition}

\noindent Part (i) relates the estimator to the economic models in Section~\ref{sec:model}. Each choice of positive weights imposes a restriction that can be justified by a common information set or by joint policy choice, and every such restriction can be imposed by a choice of weights. By part (ii), the two recursive orderings of the proxies are limiting cases of the same estimator. As $t\downarrow0$, the first proxy is given priority and $s_{12}\to0$, whereas $s_{21}\to0$ as $t\to\infty$. Neither of the two rotations of \citet{MertensRavn:2013} can be obtained with positive weights, since the two leakage coefficients have opposite signs in both rotations (Section~\ref{sec:MRempirical}).

With a common information set, $\Delta=D_\Gamma$ by Theorem~\ref{thm:extraction}. For two shocks,~(\ref{eq:thetaratio}) therefore gives
\[
\frac{w_2}{w_1}=\frac{\alpha_1}{\alpha_2}\frac{\Gamma_{22}}{\Gamma_{11}}
=\frac{\alpha_1}{\alpha_2}\frac{1-\theta}{1+\theta},
\]
where the signal strengths are evaluated at $\theta$. Equal informativeness gives the weights in Theorem~\ref{thm:ProxyOasisLeakage}. In contrast, equal weights in the tax application give $\hat\theta=0.20$, corresponding to an information set that is about $1.5$ times as informative about the PI shock as about the CI shock.

With three shocks, the three equalities $\delta_i s_{ij}=\delta_j s_{ji}$ imply $s_{12}s_{23}s_{31}=s_{21}s_{32}s_{13}$. The following proposition gives the general result.

\begin{proposition}[Diagonal symmetrizability]\label{prop:symmetrizable}
There exists a positive diagonal matrix $\Delta$ such that $\Delta S$ is symmetric if and only if $s_{ij}$ and $s_{ji}$ are either both zero or of the same sign for every pair, and
\[
\prod_{\ell=1}^m s_{i_\ell i_{\ell+1}}=\prod_{\ell=1}^m s_{i_{\ell+1}i_\ell},
\qquad i_{m+1}=i_1,
\]
for every cycle of nonzero loadings. In this case $S$ has real eigenvalues, and $\Delta S$ is positive definite if and only if all eigenvalues of $S$ are positive.
\end{proposition}

\subsection{Estimation and bootstrap inference}\label{sec:asymptotics}

Let $\hat\vartheta_T$ collect the least squares estimates of the VAR coefficients and the sample second moments of the residuals and proxies. Under symmetric leakage we have
\begin{equation}\label{eq:chain}
\hat\vartheta_T
\mapsto (\hat G_i,\hat\beta_i^\ast)_{i=1}^r
\mapsto \hat H
\mapsto (\hat\Lambda_\alpha,\hat S)
\mapsto \hat{\boldsymbol a}_\ast
\mapsto (\hat\Theta_0,\ldots,\hat\Theta_{\bar h}),
\end{equation}
where $\hat\Theta_h=\hat\Psi_h\hat\Sigma_{\hat\varepsilon\hat\varepsilon}\hat{\boldsymbol a}_\ast$ and $\bar h$ is a fixed horizon. With one proxy per shock, we simply standardize the proxies in the first step.

Under Assumptions~1--4 and the conditions in Online Appendix~\ref{oa:asymptotics}, the estimators in~(\ref{eq:chain}) are consistent and asymptotically normal. The moving-block bootstrap of \citet{JentschLunsford:2019} consistently estimates their joint limiting distribution (Proposition~\ref{prop:chainasy}). We resample the residuals and proxies jointly in blocks and repeat all steps in~(\ref{eq:chain}), including the estimation of the composite instruments and the weights. The conditions allow for conditional heteroskedasticity, in which case the usual wild bootstrap need not be valid \citep{BruggemannJentschTrenkler:2016}.

Corollary~\ref{cor:smoothfun} in Online Appendix~\ref{oa:asymptotics} gives the corresponding result for smooth functions with positive asymptotic variance. This includes the normalized responses in~(\ref{eq:decomp}) when the normalizing impact is nonzero.\footnote{For Bayesian inference in proxy VARs, see \citet{AriasRubioRamirezWaggoner:2021}.} The approximation is pointwise for fixed $\alpha_i>0$ and need not be accurate when the proxies are weak \citep{MontielOleaPaceSuriach:2021}.

With $\Lambda_w=\Lambda_\alpha^{-1}$, the maximized criterion is uninformative about instrument strength. In fact, by Theorem~\ref{thm:ProxyOasisLeakage},
\[
g(\boldsymbol a_\ast)=\sum_{i=1}^r\xi_i=\operatorname{tr}(S)=r,
\]
however small the $\alpha_i$ are. With $S=I_r$, even the individual singular values are all one. The relevant $R^2$ for shock $i$ is $\alpha_i^2$ in~(\ref{eq:lambdaAlphaSq}). For the relation between first-stage diagnostics and weak identification, see \citet{StaigerStock97}, \citet{StockYogo02}, and \citet{AndrewsStockSun:2019}. \citet{AngeliniCavaliereFanelli2024} consider the case in which the proxies for the target shocks are weak but those for the auxiliary shocks are strong.

\subsection{Inference for a given policy mix}\label{sec:weakIV_sub}

The response $B_hc$ in Proposition~\ref{prop:invariance} is invariant to the rotation but can be imprecisely estimated if $L\Sigma_{\varepsilon\bar z}$ is nearly singular. The tax proxies, for instance, may be informative about one linear combination of the tax rates but provide little information about another. In this case, a confidence set for the two responses can be unbounded \citep{Dufour97}.

Let $b^\prime=e_k^\prime B_0$, $y_t=e_k^\prime\varepsilon_t$, and $x_t=L\varepsilon_t$. With one proxy per shock, let $\check z_t$ denote the residuals from projecting the proxies on the VAR regressors. Then
\[
\mathbb{E}[\check z_t(y_t-x_t^\prime b)]=\mathbf{0}.
\]
For GDP, the responses to one-point tax \emph{cuts} are $(\gamma_{\mathrm{PI}},\gamma_{\mathrm{CI}})^\prime=-b$.

Confidence sets based on asymptotic normality of the estimated responses can be unreliable when the proxies are weak. We therefore use the statistic of \citet{AndersonRubin:1949}, whose limiting distribution under the null does not depend on the strength of the proxies. Computed from the sample residuals, the statistic is
\begin{equation}\label{eq:ARstat}
\mathrm{AR}(b)=T\bar g(b)^\prime\hat\Omega(b)^{-1}\bar g(b),\qquad
\bar g(b)=\frac{1}{T}\sum_{t=1}^T\check z_t(y_t-x_t^\prime b),
\end{equation}
where $\hat\Omega(b)$ is a centered Bartlett estimator of the long-run covariance of the summands. Under the null, a central limit theorem for $\sqrt{T}\bar g(b)$ and consistency of $\hat\Omega(b)$ for its nonsingular limiting covariance give a $\chi_r^2$ limit, without a lower bound on instrument strength. We invert the test to obtain a joint confidence set for $b$. Its projections give conservative confidence sets for the individual responses \citep{DufourTaamouti:2005}.

With two shocks, the joint Anderson--Rubin set can exclude the origin even when both projections are the entire real line. For any $b_0$ and unit vector $d$,
\[
\lim_{|\tau|\to\infty}\mathrm{AR}(b_0+\tau d)=T\bar g_d^\prime\hat\Omega_d^{-1}\bar g_d\equiv\mathrm{AR}_\infty(d),
\]
where $\bar g_d$ and $\hat\Omega_d$ are the sample mean and estimated long-run covariance of $\check z_t x_t^\prime d$, with $\hat\Omega_d$ nonsingular. If $\mathrm{AR}_\infty(e_2)$ is below the critical value, we can fix $b_1$ at \emph{any} value and make $|b_2|$ large enough to avoid rejection. In Section~\ref{sec:MRempirical}, both $\mathrm{AR}_\infty(e_1)$ and $\mathrm{AR}_\infty(e_2)$ are below the $95\%$ critical value, whereas $\mathrm{AR}(\mathbf{0})$ exceeds it.

Minimizing $\mathrm{AR}_\infty(d)$ over unit vectors gives a test statistic for reduced rank of $\mathbb{E}[\check z_t x_t^\prime]$. At a regular null of rank $r-1$ the limiting distribution is $\chi_1^2$ (Online Appendix~\ref{oa:taxextra}). The $\chi_r^2$ critical value gives a conservative test for rank less than $r$.

At horizons $h>0$ we estimate $B_h$ by $\hat\Psi_h\hat B_0$ and report moving-block bootstrap intervals. These intervals do not have the weak-instrument robustness of the Anderson--Rubin sets.

\section{Testable Implications}\label{sec:ranktest}

In Section~\ref{sec:ProxyApplications} we consider two applications. The first uses the two narrative tax proxies of \citet{MertensRavn:2013}, one for each tax shock. The second uses the $17$ proxies of \citet{StockWatson:2012}, which we group into six blocks according to the shock they are intended to measure. The two applications illustrate different restrictions on the linear projections of the proxies on the VAR innovations. For the two tax proxies we test whether the projections are uncorrelated. For the Stock--Watson proxies we test whether the projections are proportional within each block. Neither test requires us to select a rotation.

\subsection{Exclusion restrictions}\label{sec:exclusions}

Under Assumptions~1--3, the second moments are consistent with classical exclusion ($S=I_r$) if and only if $H$ is diagonal (Proposition~\ref{prop:idset}). For two shocks,
\[
H_{12}=\alpha_1\alpha_2(s_{12}+s_{21}).
\]
In Section~\ref{sec:MRempirical} we use a bootstrap confidence interval for $H_{12}$ to test the hypothesis of no leakage. In the full identified set, $H_{12}=0$ is also consistent with $s_{12}=-s_{21}\ne0$. Within the admissible subset, $H_{12}=0$ implies $S=I_2$ (Proposition~\ref{prop:weightindex}).

The exclusion of the auxiliary shocks has a different implication. By Lemma~\ref{lem:LinProject}, under Assumption~1 the projections of all $k$ proxies lie in the span of the $r$ target shocks. Hence
\[
\operatorname{rank}(\Sigma_{Z\varepsilon})\le r.
\]
Conversely, if this inequality holds, we can choose $r$ orthonormal linear combinations of $\varepsilon$ whose span contains all the projections. The remaining $n-r$ shocks are then uncorrelated with all the proxies.

Thus, the rank restriction is testable only if $k>r$ and $n>r$. It cannot be tested in the tax application, where $k=r=2$, or in that of \citet{StockWatson:2012}, where we have $17$ proxies but $n=r=6$ and thus no auxiliary shocks.

The rank restriction tells us whether \emph{some} rotation satisfies Assumption~1. To test exclusion for given shocks we need additional information, for instance from independent non-Gaussian shocks \citep{GourierouxMonfortRenno:2017} or changes in volatility \citep{Rigobon:2003}.

\subsection{Proportional leakage}\label{sec:proportionality}

Under Assumption~1, it follows from Lemma~\ref{lem:LinProject} that
\[
\operatorname{rank}(\Sigma_{Z_i\varepsilon})
=\operatorname{rank}\bigl(\boldsymbol{\phi}_{i1},\ldots,\boldsymbol{\phi}_{ir}\bigr).
\]
Since $\boldsymbol{\phi}_{ii}\ne\mathbf{0}$ by Assumption~2, this rank is one if and only if each $\boldsymbol{\phi}_{ij}$ is proportional to $\boldsymbol{\phi}_{ii}$, as required by Assumption~3. This holds, for instance, when the proxies measure a common source as in Lemma~\ref{lem:latentsource}.

If each block has rank one, then $\operatorname{rank}(\Sigma_{Z\varepsilon})\le r$, but the converse need not hold. Rank one does not rule out correlation with auxiliary shocks, since under Assumption~3 the projections remain proportional if $\operatorname{cov}(Z_i,v)=\boldsymbol{\phi}_{ii}c^\prime$ for some $c\ne\mathbf{0}$. Thus, a rejection can be due to a violation of Assumption~1 or~3, and the rank restriction does not test the symmetry of $S$.

\subsection{A rank diagnostic}\label{sec:rankdiagnostic}

Under Assumptions~1--3, $G_i$ has a single nonzero eigenvalue (Lemma~\ref{lem:ZieInv}). In Section~\ref{sec:baseline} we used the corresponding eigenvector to construct the composite instrument, and here we use the remaining eigenvalues to test proportionality.

Let $\hat\lambda_{i,1}\ge\cdots\ge\hat\lambda_{i,k_i}$ be the eigenvalues of $\hat G_i$ computed from the $T_i$ observations for which all proxies in block $i$ and all innovations are observed. These are the squared sample canonical correlations between $Z_i$ and $\varepsilon$, supplemented by zeros if $k_i>n$. For $k_i>1$ we use the trace statistic of \citet{Anderson:1951},
\begin{equation}\label{eq:J_trace}
\mathcal{J}_i=-T_i\sum_{m=2}^{k_i}\log(1-\hat\lambda_{i,m}).
\end{equation}
For independent draws of $(Z_i,\varepsilon)$ from a nonsingular normal distribution, $\mathcal{J}_i$ is asymptotically $\chi^2_{(k_i-1)(n-1)}$ under the rank-one hypothesis. More generally, the limit can be a weighted sum of $\chi_1^2$ variables \citep{RobinSmith:2000}. We report $p$-values using the $\chi^2$ reference both for~(\ref{eq:J_trace}) and with $T_i$ replaced by the Bartlett-type multiplier $T_i-1-(k_i+n+1)/2$. This adjustment does not correct for conditional heteroskedasticity.

Online Appendix~\ref{oa:SW} also reports a rank statistic in the spirit of \citet{KleibergenPaap:2006}. We project the whitened cross products onto the orthogonal complements of the leading left and right singular vectors of their sample mean. We use a Bartlett estimate of the long-run covariance to test whether the resulting $(k_i-1)(n-1)$ means are zero. This statistic overrejects in several designs, even with independent observations. We therefore base our conclusions on $\mathcal{J}_i$ and report the rank statistic only as a robustness check.

In Section~\ref{sec:SW2012emprical} we treat the estimated factor innovations as observed. In simulations calibrated to the uncertainty block, the rejection frequency of~(\ref{eq:J_trace}) under the null ranges from $4.4\%$ to $6.8\%$ at the nominal $5\%$ level (Online Appendix~\ref{oa:MC}). For the monetary policy block, with just $28$ observations, the range is $14.1\%$ to $16.5\%$. We therefore do not interpret the $p$-values for this block.

\section{Empirical Results}\label{sec:ProxyApplications}

We return to the tax example of Section~\ref{sec:taxexample}. We first vary the restriction used to separate the two shocks and then consider the precision with which we can estimate the response to a given tax mix. With one proxy for each tax shock, we cannot test proportional leakage. For this purpose we use the data of \citet{StockWatson:2012}, who have several proxies for each structural shock.

\subsection{Personal and corporate income tax shocks}\label{sec:MRempirical}\label{sec:symmdefense2}

We use the quarterly U.S.\ data of \citet{MertensRavn:2013}. The VAR includes the average personal income (PI) and corporate income (CI) tax rates and the logarithms of the two tax bases, government spending, real GDP, and federal debt. With four lags and an intercept, we have $T=224$ observations from 1951:Q1 to 2006:Q4. The two narrative series measure exogenous changes in PI and CI tax liabilities and are nonzero in $13$ and $16$ quarters, respectively. Of the $18$ quarters in which at least one series is nonzero, $11$ have changes in both PI and CI tax liabilities. The proxies are the two series centered about the means of their nonzero observations.

We use the residual moving-block bootstrap of \citet{JentschLunsford:2019}, as implemented by \citet{MertensRavn:2019}. Unless otherwise stated, we use a block length of $19$ quarters and report Hall intervals based on the same $10{,}000$ draws. The bands for the impulse responses are pointwise. We resample the centered proxies, such that the reported inference treats the centering as fixed. Recomputing the means in each bootstrap sample changes some of the intervals (Online Appendix~\ref{oa:taxextra}).

The sample covariance matrix of the projections of the standardized proxies on the VAR innovations and the corresponding correlation are
\[
\hat H=\begin{bmatrix}0.0633&0.0190\\ 0.0190&0.0293\end{bmatrix},
\qquad \hat\rho=0.441.
\]
Thus, setting both leakage coefficients to zero does not reproduce the sample moments. The $95\%$ bootstrap interval for $H_{12}$ is $[-0.069,0.050]$, however, and we do not reject the hypothesis of no leakage ($p=0.65$). The $p$-value is the largest $a$ for which the Hall interval with coverage $1-a$ includes zero.

Under Assumption~4 we obtain $\hat s=0.233$, $\hat\alpha_{\mathrm{PI}}^2=0.060$, and $\hat\alpha_{\mathrm{CI}}^2=0.028$. The second symmetric solution in Proposition~\ref{prop:twobranch} gives $\hat s_+=4.30$ and signal strengths of $0.0032$ and $0.0015$. At this solution each proxy loads more than four times as heavily on the other shock as on its own, and it is ruled out because $S$ is not positive definite.

The recursive restrictions of \citet{MertensRavn:2013} are imposed on the cyclically adjusted tax-rate innovations. For the rotation used to identify the PI shock these restrictions imply
\[
(s_{\mathrm{PI,CI}},s_{\mathrm{CI,PI}})=(-0.388,1.087)
\]
and for the CI shock they imply $(-0.314,0.952)$ (Online Appendix~\ref{oa:taxextra}). In the first case the CI proxy loads more heavily on the PI shock than on the CI shock. In both cases the two loadings off the diagonal have opposite signs, which is not possible with a common information set (Theorem~\ref{thm:extraction}).

\begin{figure}[!htbp]
    \centering
    \includegraphics[width=\textwidth]{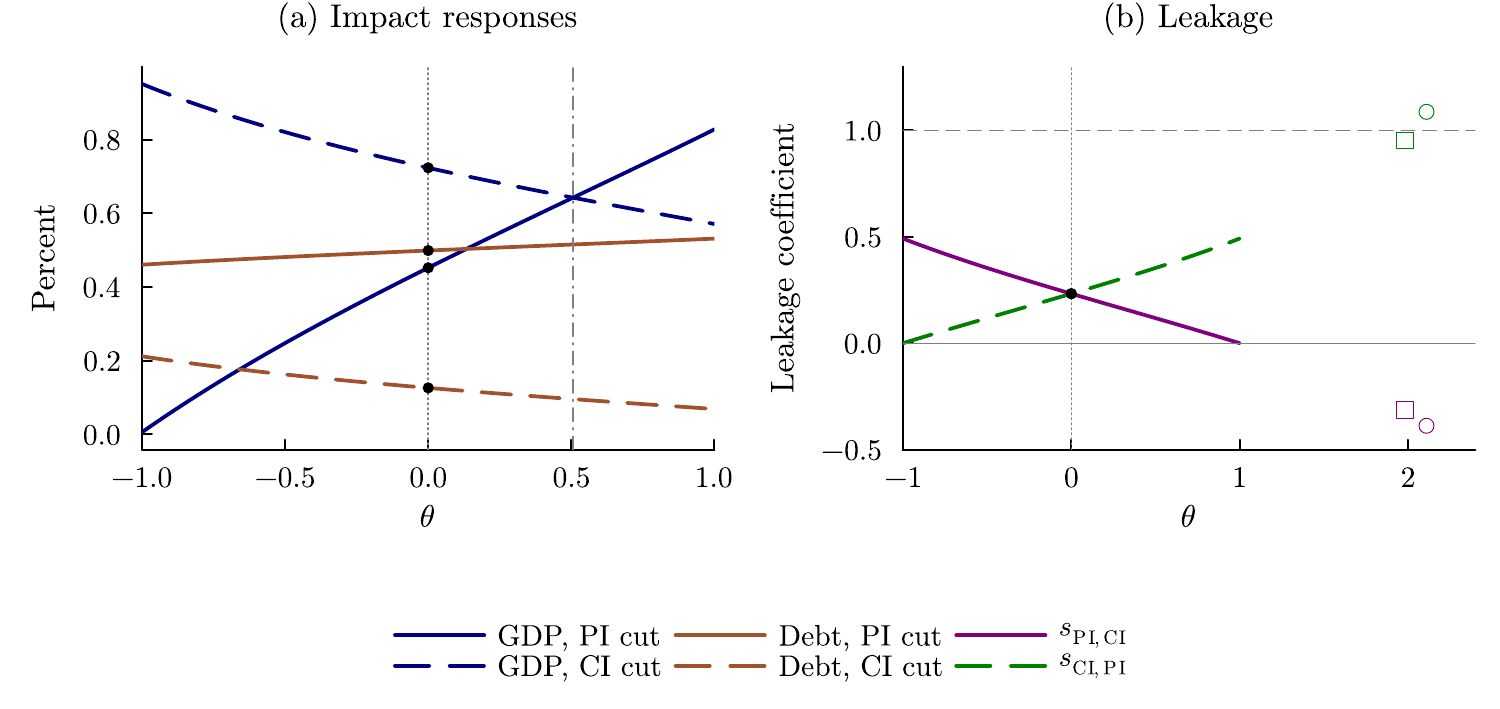}
    \caption{The two tax shocks as a function of $\theta$. Panel (a) gives the estimated impact responses, in percent, to a one-point cut in the indicated rate. The vertical lines mark symmetric leakage and the value of $\theta$ at which the GDP responses coincide. Panel (b) gives the two leakage coefficients. The circles and squares correspond to the rotations of \citet{MertensRavn:2013} for the PI and CI shocks, respectively. The black dots in both panels correspond to symmetric leakage.}
    \label{fig:sensitivity_band}
\end{figure}

Table~\ref{tab:sensitivity_band} and Figure~\ref{fig:sensitivity_band} give the estimates along the admissible arc in Section~\ref{sec:twotargets}. Equal informativeness gives $\theta=0$ and the symmetric estimates in Table~\ref{tab:tax_impact}. As $\theta$ tends to $1$, the loading of the PI proxy on the CI shock tends to zero. As $\theta$ tends to $-1$, the loading of the CI proxy on the PI shock tends to zero. Thus, the two own-proxy estimates in Table~\ref{tab:tax_impact} are obtained at opposite ends of the arc.

\begin{table}[!htbp]
    \caption{The Admissible Arc for the Two Tax Proxies}
    \label{tab:sensitivity_band}
    \centering
    \begin{tabular*}{\textwidth}{@{\extracolsep{\fill}}cc cc cc@{}}
        \toprule
        \multicolumn{6}{@{}l}{\textit{A. Leakage and signal strength}} \\
        \addlinespace
        $\theta$ & $\Gamma_{11}/\Gamma_{22}$ & $s_{\mathrm{PI,CI}}$ & $s_{\mathrm{CI,PI}}$ & $\alpha_{\mathrm{PI}}^2$ & $\alpha_{\mathrm{CI}}^2$ \\
        \midrule
        $-1$ & 0.00 & $0.492$ & $0.000$ & $0.051$ & $0.029$ \\
        $-0.5$ & 0.33 & $0.354$ & $0.118$ & $0.056$ & $0.029$ \\
        $0$ & 1.00 & $0.233$ & $0.233$ & $0.060$ & $0.028$ \\
        $0.5$ & 3.00 & $0.118$ & $0.354$ & $0.062$ & $0.026$ \\
        $1$ & $\infty$ & $0.000$ & $0.492$ & $0.063$ & $0.024$ \\
        \bottomrule
    \end{tabular*}

    \bigskip
    \begin{tabular*}{\textwidth}{@{\extracolsep{\fill}}c ccc ccc@{}}
        \toprule
        \multicolumn{7}{@{}l}{\textit{B. Impact responses}} \\
        \addlinespace
        & \multicolumn{3}{c}{PI tax cut} & \multicolumn{3}{c}{CI tax cut} \\
        \cmidrule(lr){2-4}\cmidrule(lr){5-7}
        $\theta$ & CI rate & GDP & Debt & PI rate & GDP & Debt \\
        \midrule
        $-1$ & $+3.141$ & $0.006$ & $0.460$ & $-0.282$ & $0.951$ & $0.212$ \\
        $-0.5$ & $+2.661$ & $0.248$ & $0.481$ & $-0.200$ & $0.820$ & $0.163$ \\
        $0$ & $+2.254$ & $0.452$ & $0.499$ & $-0.139$ & $0.723$ & $0.126$ \\
        $0.5$ & $+1.880$ & $0.640$ & $0.515$ & $-0.089$ & $0.643$ & $0.096$ \\
        $1$ & $+1.508$ & $0.828$ & $0.531$ & $-0.043$ & $0.571$ & $0.069$ \\
        \bottomrule
    \end{tabular*}
    \begin{minipage}{\textwidth}
    \vspace{0.5em}
    \footnotesize\textit{Notes:} Points of the low-leakage arc~(\ref{eq:leakcurve}) indexed by $\theta$ in~(\ref{eq:thetadef}). The PI shock is the first shock. $\theta=0$ is symmetric leakage. The first and last rows are limiting cases, in which the CI proxy and the PI proxy, respectively, have zero leakage. $\Gamma_{11}/\Gamma_{22}=(1+\theta)/(1-\theta)$ is the relative informativeness of a common information set that rationalizes the point (Theorem~\ref{thm:extraction}). When the proxies are themselves functions of this information, the restriction~(\ref{eq:recordbound}) holds at the fitted moments for $\theta$ between $-0.886$ and $0.946$. Units as in Table~\ref{tab:tax_impact}. Point estimates.
    \end{minipage}
\end{table}

Consider a one-point cut in the PI rate. As we move from left to right in Figure~\ref{fig:sensitivity_band}, the associated increase in the CI rate falls from $3.141$ to $1.508$ percentage points. By~(\ref{eq:taxmix}), this increases the estimated response of GDP from $0.006$ to $0.828$ percent. The corresponding change for federal debt is small, from $0.460$ to $0.531$ percent. For a cut in the CI rate, the associated cut in the PI rate becomes smaller and the estimated GDP response falls from $0.951$ to $0.571$ percent.

Under symmetric leakage the estimated GDP responses are $0.452$ percent for the PI shock and $0.723$ percent for the CI shock. Suppose instead that the legislative record is three times as informative about the PI shock as about the CI shock. By~(\ref{eq:thetaratio}) this gives $\theta=0.5$, for which the two estimates are nearly identical, $0.640$ and $0.643$ percent. The PI shock has the larger estimated effect only for $\theta$ above approximately $0.51$. This comparison concerns the two shocks, each normalized to lower its own tax rate by one point. If the other tax rate is held fixed, the PI cut has the larger estimated effect for every rotation.

If the narrative proxies are themselves functions of the legislative record,~(\ref{eq:recordbound}) further restricts $\theta$ to the interval $[-0.886,0.946]$ at the sample moments. Both rankings of the two tax shocks are still possible, since this interval includes values above $0.51$. The corresponding range for the GDP response to the PI cut is $[0.066,0.807]$ percent. These ranges describe how the point estimates vary over the admissible rotations and are not confidence intervals.

For the PI shock the difference between the published and symmetric estimates of the impact response of GDP is $1.407-0.452=0.955$ percentage points. We compute this difference in each bootstrap sample, which gives a $68\%$ interval of $[0.38,2.25]$ and a $90\%$ interval of $[-3.34,7.21]$.

\begin{figure}[!htbp]
    \centering
    \includegraphics[width=\textwidth]{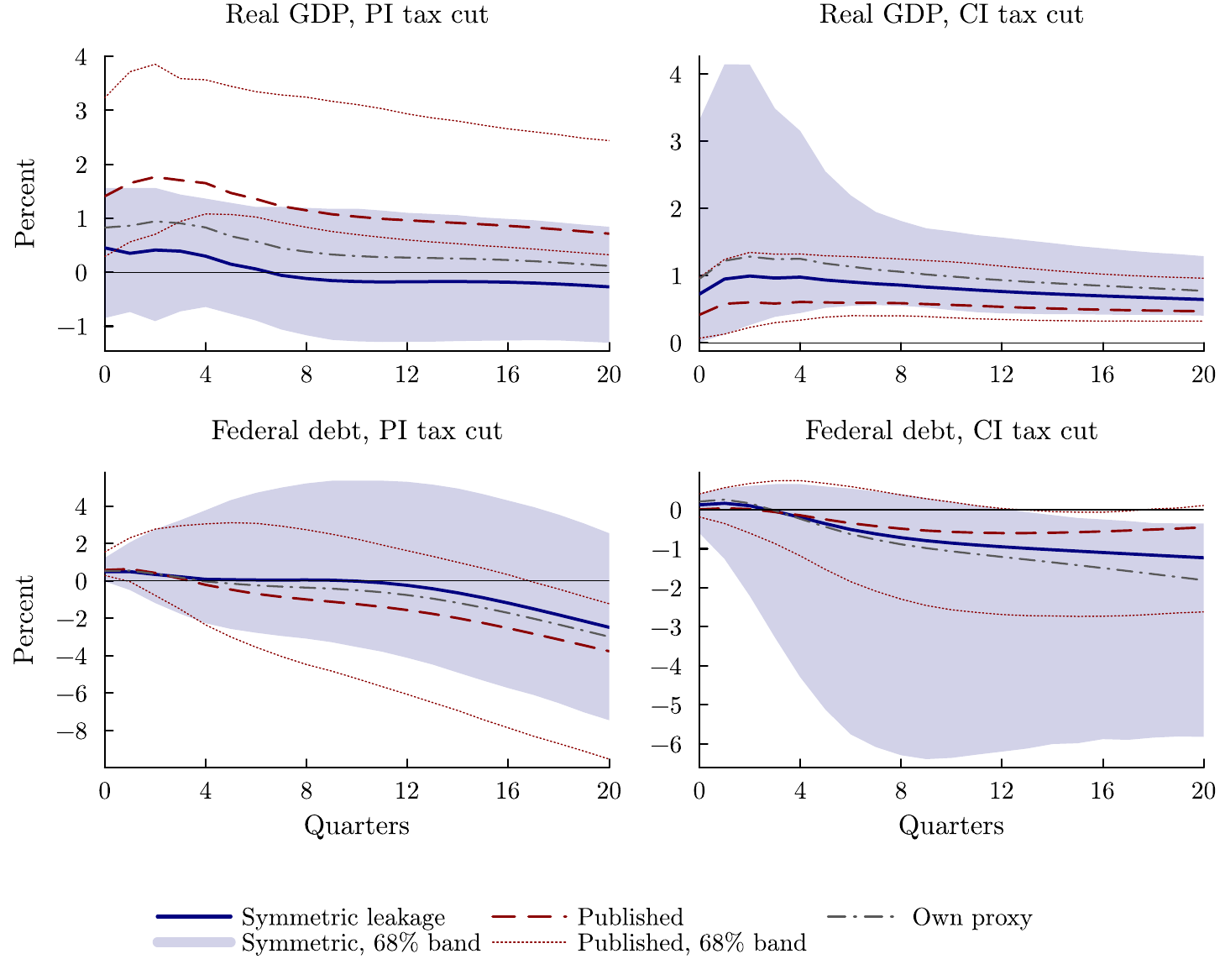}
    \caption{Estimated responses of real GDP and federal debt, in percent, to a one-point cut in the PI rate (left) and the CI rate (right). The shaded areas and dotted lines give pointwise $68\%$ Hall intervals for the symmetric and published estimates, respectively. For the own-proxy estimates, only the proxy for the shock in the indicated column is assumed to have zero leakage.}
    \label{fig:mr_paths}
\end{figure}

Figure~\ref{fig:mr_paths} gives the responses over the first $20$ quarters. For the PI cut the published and own-proxy estimates of the GDP response peak after two quarters at $1.77$ and $0.94$ percent, respectively. Under symmetric leakage the largest response is on impact, and the response turns negative after six quarters. The largest root of the estimated companion matrix has modulus $0.997$.

The pointwise $68\%$ bands for the GDP response to the PI cut exclude zero at all horizons for the published estimates and include zero at all horizons for the symmetric estimates. This comparison is sensitive to the construction of the intervals. For instance, the bootstrap median of the published impact response is $0.80$ percent, well below the estimate of $1.41$ percent. The $68\%$ Hall interval is $[0.29,3.23]$, whereas the corresponding percentile interval is $[-0.42,2.52]$. Table~\ref{tab:tax_blocklength} in the Online Appendix gives results for alternative block lengths and with recomputed means.

The last rows of the two panels of Table~\ref{tab:tax_impact} give the estimates $\hat\gamma_{\mathrm{PI}}=1.586$ and $\hat\gamma_{\mathrm{CI}}=0.503$ for a cut in one tax rate holding the other fixed. Although the estimates do not depend on how we separate the shocks, their precision depends on how much independent variation in the two tax rates the proxies explain.

For the hypothesis $\gamma_{\mathrm{PI}}=\gamma_{\mathrm{CI}}=0$ the Anderson--Rubin statistic in~(\ref{eq:ARstat}) is $6.35$ ($p=0.042$) with a Bartlett bandwidth of four quarters. For bandwidths of $0$, $8$, and $19$ quarters the $p$-values range from $0.021$ to $0.048$. Thus, we reject the hypothesis that neither tax cut affects GDP on impact.

\begin{figure}[!htbp]
    \centering
    \includegraphics[width=0.64\textwidth]{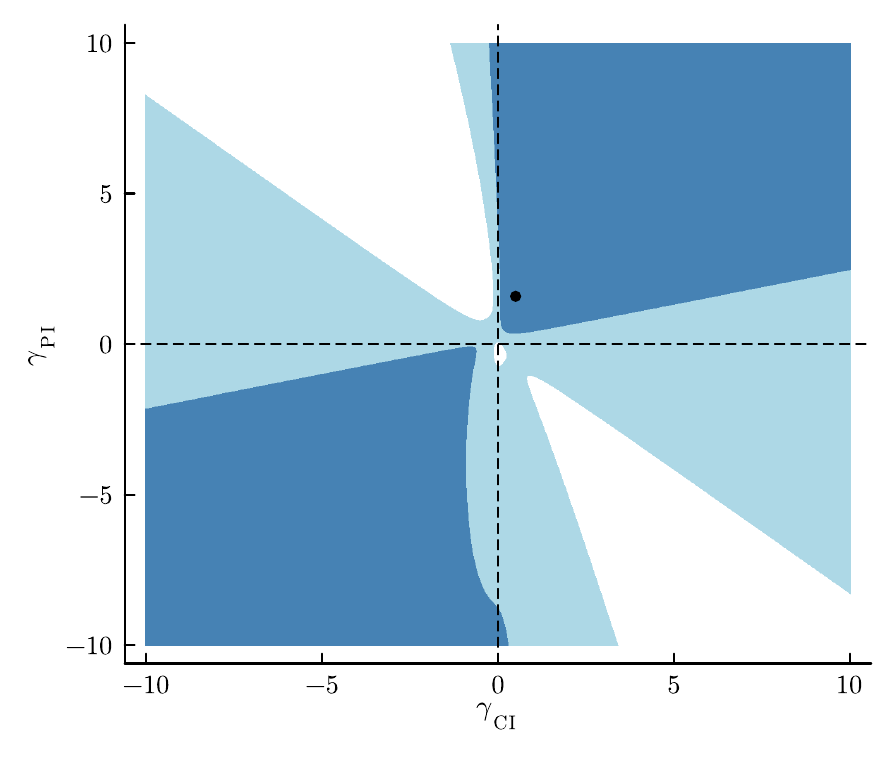}
    \caption{Joint Anderson--Rubin confidence sets for the impact responses of GDP, in percent, to a one-point cut in one tax rate holding the other fixed. The horizontal axis gives $\gamma_{\mathrm{CI}}$ and the vertical axis $\gamma_{\mathrm{PI}}$. The dark and light shading give the $68\%$ and $95\%$ sets, respectively, for a Bartlett bandwidth of four quarters. The dot gives the point estimates. Both sets extend beyond the limits of the figure.}
    \label{fig:ar_set}
\end{figure}

Yet we cannot reject \emph{any} given value of $\gamma_{\mathrm{PI}}$ if we leave $\gamma_{\mathrm{CI}}$ unrestricted. For fixed $\gamma_{\mathrm{PI}}$ the statistic tends to $3.08$ as $|\gamma_{\mathrm{CI}}|\to\infty$, well below the $95\%$ critical value of $5.99$. Interchanging the two rates gives a limit of $1.83$. Thus, the joint $95\%$ confidence set in Figure~\ref{fig:ar_set} excludes the origin, but its projection on either axis is the entire real line. The joint set contains values for which the PI cut has the larger effect on GDP and values for which the CI cut has the larger effect.

An unbounded confidence set is to be expected if the two proxies are informative about the same linear combination of the two tax rates. Minimizing $\mathrm{AR}_\infty(d)$ over directions $d$ gives $0.79$ ($p=0.37$), so we do not reject rank one for the matrix of covariances between the proxies and the two tax-rate innovations. Its determinant changes sign in $36.4\%$ of the bootstrap samples. For $\gamma_{\mathrm{PI}}$ the $68\%$ and $95\%$ bootstrap intervals are $[-0.88,7.41]$ and $[-24.5,30.5]$, respectively. Figure~\ref{fig:joint_paths} in the Online Appendix gives the responses at subsequent horizons.

The largest change in CI tax liabilities in the narrative record occurs in 1986:Q4, when the PI proxy is zero. The change is associated with the repeal of the investment tax credit under the Tax Reform Act of 1986 \citep[p.~1223]{MertensRavn:2013}. How much does this observation matter for the estimated effect of a \emph{personal} income tax cut?

We hold the estimated VAR fixed and omit the narrative observations for one quarter at a time. We either set the centered observations for the quarter to zero or omit the observations before centering the two series. Table~\ref{tab:tax_influence} in the Online Appendix gives the results.

Omitting 1986:Q4 changes $\hat\gamma_{\mathrm{PI}}$ from $1.59$ to $-2.40$ percent by the first calculation and to $-0.51$ percent by the second. The same Act accounts for a reduction in PI tax liabilities in 1987:Q1, and the estimate is $-0.55$ percent if we omit both observations and recenter the proxies. Thus, an observation on CI liabilities alone has a large influence on the estimated effect of a PI cut. To hold the CI rate fixed we need information about how \emph{both} rates respond. For the PI shock under symmetric leakage the estimate falls from $0.45$ percent to about zero when we omit 1986:Q4.

Omitting either of the two largest changes in PI liabilities increases the estimate. Excluding 1964:Q2 raises $\hat\gamma_{\mathrm{PI}}$ to $4.29$ and $4.18$ percent, respectively, and omitting 2003:Q3 raises it to $2.61$ and $2.22$ percent. For each of the remaining $15$ quarters both estimates are between $0.98$ and $1.63$ percent.

\subsection{The Stock--Watson proxies}\label{sec:SW2012emprical}

\citet{StockWatson:2012} use $17$ proxies, one at a time, to study six types of shocks. We group the proxies by the shock they are intended to measure and ask whether the proxies in each block satisfy the rank restriction in Section~\ref{sec:proportionality}. We treat the innovations to the six factors estimated from their panel of $200$ quarterly U.S.\ series as observed. Since the proxies cover different periods, we compute $\mathcal J_i$ using the $T_i$ quarters for which all proxies in block $i$ and the six innovations are observed. Table~\ref{tab:sw2012_shocks} in the Online Appendix gives the composition of the blocks.

\begin{table}[!htbp]
    \caption{Rank Diagnostics for the Stock and Watson (2012) Proxy Blocks}
    \label{tab:rank_tests}
    \centering
    \setlength{\tabcolsep}{4.5pt}
    \begin{tabular*}{\textwidth}{@{\extracolsep{\fill}}l cc cc cccc@{}}
        \toprule
        & & & & & \multicolumn{4}{c}{Rank-one null} \\
        \cmidrule(lr){6-9}
        Shock category & $k_i$ & $T_i$ & $\hat\alpha_i^2$ & $\hat\lambda_{i,1}$ & $\mathcal{J}_i$ & df & $p$ & $p_{\mathrm{B}}$ \\
        \midrule
        Oil                  & 3 & 135 & 0.198 & 0.213 & 15.14 & 10 & 0.127 & 0.153 \\
        Monetary             & 4 & 28 & 0.445 & 0.461 & 20.64 & 15 & 0.149 & 0.392 \\
        Productivity         & 2 & 178 & 0.237 & 0.387 & 13.44 & 5 & 0.020 & 0.023 \\
        Uncertainty          & 2 & 104 & 0.364 & 0.736 & 27.79 & 5 & $<0.001$ & $<0.001$ \\
        Liquidity/Financial  & 3 & 75 & 0.320 & 0.611 & 23.91 & 10 & 0.008 & 0.015 \\
        Fiscal               & 3 & 190 & 0.041 & 0.066 &  4.52 & 10 & 0.921 & 0.929 \\
        \bottomrule
    \end{tabular*}
    \begin{minipage}{\textwidth}
    \vspace{0.5em}
    \footnotesize\textit{Notes:} $k_i$ is the number of proxies in block $i$ and $T_i$ the number of quarters in which they and the six factor innovations are all observed. $\hat\alpha_i^2$ is the signal strength in the six-block system with pairwise-complete covariances, and $\hat\lambda_{i,1}$ the largest squared canonical correlation on the block-complete sample. $\mathcal{J}_i$ is the statistic~(\ref{eq:J_trace}) with $(k_i-1)(n-1)$ degrees of freedom. $p$ uses the $\chi^2$ reference, and $p_{\mathrm{B}}$ uses the Bartlett-type multiplier $T_i-1-(k_i+n+1)/2$ in place of $T_i$. The Bonferroni threshold for six blocks is $0.05/6\approx0.0083$.
    \end{minipage}
\end{table}

Consider the two uncertainty proxies, the innovations in the VIX and in the common component of the economic policy uncertainty index. For this block we have $104$ observations, $\hat\lambda_{i,1}=0.736$, and it follows from~(\ref{eq:J_trace}) that
\[
\hat\lambda_{i,2}=1-\exp(-\mathcal{J}_i/T_i)=1-\exp(-27.79/104)\simeq0.23.
\]
The six factor innovations thus explain $73.6\%$ of the variation in the composite instrument estimated on these $104$ observations and about $23\%$ of the variation in the linear combination of the two proxies that is uncorrelated with it. If the two proxies have proportional loadings, the second population $R^2$ is zero, since one linear combination of the proxies is then uncorrelated with all six factor innovations. The two $p$-values in Table~\ref{tab:rank_tests} are below $0.001$. We therefore reject proportionality for this block even at the Bonferroni level of $0.05/6$. The rank statistic in the spirit of \citet{KleibergenPaap:2006} leads to the same conclusion. At a bandwidth of four quarters, only $0.5\%$ of the statistics simulated under the null exceed the observed value (Online Appendix~\ref{oa:MC}).

For liquidity and financial risk the conclusion depends on the Bartlett adjustment. The unadjusted $p$-value of $0.008$ is just below $0.05/6$, whereas the adjusted $p$-value is $0.015$. For productivity the two $p$-values, $0.020$ and $0.023$, are above this level, and we do not reject for oil or fiscal policy. The result for fiscal policy is less informative, because the rejection frequency under the alternative in Table~\ref{tab:mc_ranktest} is only $8$ to $10$ percent at the estimated signal strength of $0.041$. For monetary policy the four proxies overlap for just $28$ quarters, and we do not interpret the $p$-values.

The rejection for the uncertainty block also has implications for the other blocks. We recover $S$ jointly, so replacing the two uncertainty proxies by a single instrument can affect the decomposition for all six shocks. We therefore use the symmetric decomposition in Online Appendix~\ref{oa:SW} only to describe the sample moments.

\section{Concluding Remarks}\label{sec:conclusion}

Proxies for different structural shocks are often constructed from the same source, or are measures of policies that are decided jointly. It is therefore unrealistic to expect that one can find a proxy for each shock that is uncorrelated with all the other shocks of interest. We have studied what can be learned when the proxies are correlated with several shocks. We have shown that the construction of the proxies restricts the relative size of the leakage, and that the response to a given policy change can be estimated without separating the shocks.

If the question concerns an individual shock, the shocks must be separated, which requires an assumption about leakage. If the proxies are based on the same information set, the ratio of the leakage coefficients is determined by how much information is available about one shock relative to the other. Joint policy choice and the weights in our estimator give the same class of leakage matrices. This is convenient because the identifying assumption can be stated in terms of how the proxies are constructed, and we can determine how much it would have to change to reverse a conclusion. In the tax application, the personal income tax shock has the larger estimated impact on GDP only if the legislative record is more than three times as informative about this shock as about the corporate income tax shock. If such a large ratio is implausible, the corporate income tax shock has the larger estimated impact, and this conclusion does not require equal informativeness.

If the question instead concerns a given policy change, such as a cut in one tax rate with the other unchanged, the estimate is the same for every rotation. The ranking of the two taxes is then reversed, because the personal income tax shock is associated with an increase in the corporate rate. The response to a policy shock should therefore be reported along with the impact responses of the other policy variables. This makes it possible to determine if two studies disagree about the effects of a policy change or only about the policy mix.

A response that is the same for every rotation can still be imprecisely estimated. In the tax application, the joint $95\%$ Anderson--Rubin confidence set places no bound on the response to either tax cut with the other rate held fixed. More precise estimates would require proxies that explain more independent variation in the two tax rates. The assumptions about the proxies can also be violated. We reject proportional loadings for the two uncertainty proxies of \citet{StockWatson:2012}, but not for their oil or fiscal policy proxies. It would be interesting to extend the analysis to proxies for the same shock that are constructed from different information sets, since their loadings need not be proportional.

The same issues arise when a monetary policy announcement contains news about both the current policy rate and its future path, or when changes in government spending and taxes are part of the same legislation. In such applications, it is useful to begin with the policy change of interest. If it is specified for all the policy variables, the shocks need not be separated. If the question concerns an individual shock, our results show what has to be assumed about the proxies.

\begingroup\singlespacing\small
\medskip\noindent\textbf{Acknowledgements.} We thank Reinhard Ellwanger, Evi Pappa, Kyle Jurado, Valerie Ramey, and seminar and conference participants at Indiana University, the University of Pittsburgh, Seoul National University, and the Applied Time Series Econometrics Workshop at the St.~Louis Fed for constructive comments. We are especially grateful to Oriol Gonz\'alez-Casas\'us for his discussion of an earlier version of our paper at the 13th ECB Conference on Forecasting Techniques.

\medskip\noindent\textbf{Funding.} Chen Tong acknowledges financial support from the Youth Fund of the National Natural Science Foundation of China (72301227) and the Fujian Provincial Natural Science Foundation of China (2025J08008).

\medskip\noindent\textbf{Competing Interests.} The authors declare that they have no competing interests.

\medskip\noindent\textbf{Data and Code Availability.} We use the replication data of \citet{MertensRavn:2013}, \citet{MertensRavn:2019}, and \citet{StockWatson:2012}. The computations are carried out in Julia with random seed $19421021$. The replication code and data are in the folder \texttt{Proxy} of the repository \url{https://github.com/reinhardhansen/OASIS-Replication}.

\endgroup

\clearpage
\begingroup
\singlespacing\small
\setlength{\bibsep}{6pt plus 1pt}

\endgroup
\clearpage

\appendix
\setcounter{equation}{0}
\renewcommand{\theequation}{A.\arabic{equation}}
\renewcommand{\thelemma}{A.\arabic{lemma}}
\setcounter{lemma}{0}
\renewcommand{\theHequation}{A.\arabic{equation}}
\providecommand{\theHlemma}{}
\renewcommand{\theHlemma}{A.\arabic{lemma}}
\setstretch{1.055}
\section{Proofs of the Main Results}\label{app:proofs}

\noindent{\bf Proof of Theorem~\ref{thm:extraction}.}
\emph{(i)} Since $m=\mathbb{E}[u|\mathcal{I}]$ and $\mathbb{E}[v|\mathcal{I}]=\mathbf{0}$,
\[
K=\mathbb{E}[mu^\prime]=\mathbb{E}\{m\mathbb{E}[u^\prime|\mathcal{I}]\}=\Gamma,\qquad
\mathbb{E}[mv^\prime]=\mathbb{E}\{m\mathbb{E}[v^\prime|\mathcal{I}]\}=\mathbf{0}.
\]
It follows from~(\ref{eq:latentPhi}) that $S=D_\Gamma^{-1}\Gamma$. Moreover, $\Gamma_{ii}>0$ since $\Gamma\succ0$, and $1=\operatorname{var}(u_i)=\Gamma_{ii}+\operatorname{var}(u_i-m_i)$.

\emph{(ii)} By (i), $\Gamma_{ii}s_{ij}=\Gamma_{ij}=\Gamma_{jj}s_{ji}$, such that $s_{ij}s_{ji}=\Gamma_{ij}^2/(\Gamma_{ii}\Gamma_{jj})=\operatorname{corr}(m_i,m_j)^2<1$, where the inequality follows from $\Gamma\succ0$.
\hfill$\square$\medskip{}

\noindent{\bf Proof of Lemma~\ref{lem:latentsource}.}
\emph{(i)} Taking covariances with $v$ and $u_j$, respectively, yields $\operatorname{cov}(Z_i,v)=\mathbf{0}$ and $\boldsymbol{\phi}_{ij}=K_{ij}\boldsymbol{g}_i$. Since $K_{ii}>0$ and the first element of $\boldsymbol{g}_i$ is positive, $\boldsymbol{\phi}_{ii,1}>0$. If $\operatorname{var}(c^\prime Z_i)=0$, then $0=c^\prime\boldsymbol{\phi}_{ii}=K_{ii}c^\prime\boldsymbol{g}_i$, such that $c^\prime\boldsymbol{g}_i=0$. Hence $0=\operatorname{var}(c^\prime Z_i)=\operatorname{var}(c^\prime e_i)$, which implies $c=\mathbf{0}$ since $\operatorname{var}(e_i)\succ0$. This establishes Assumptions~1 and~2. Assumption~3 follows from $\boldsymbol{\phi}_{ij}=(K_{ij}/K_{ii})\boldsymbol{\phi}_{ii}$, with $S=D_K^{-1}K$.

\emph{(ii)} If $K=K^\prime\succ0$, then $D_KS=K=S^\prime D_K$ and
\[
s_{ij}-s_{ji}=K_{ij}\left(\frac{1}{K_{ii}}-\frac{1}{K_{jj}}\right),
\]
which gives the stated equivalence.

\emph{(iii)} If $D_K=\kappa I_r$, then $S=K/\kappa$ is symmetric positive definite with unit diagonal. Its $2\times2$ principal minors are $1-s_{ij}^2>0$.
\hfill$\square$\medskip{}

\noindent{\bf Proof of Proposition~\ref{prop:idset}.}
By Lemma~\ref{lem:LinProject}, $\bar\Phi\bar\Phi^\prime=H$, so $Q=H^{-1/2}\bar\Phi$ is orthogonal. Hence $\bar\Phi=H^{1/2}Q$ and $\Theta_0=\Sigma_{\varepsilon\bar z}(\bar\Phi^\prime)^{-1}=NQ$.

Conversely, let $Q\in O(r)$ and set $\boldsymbol{a}=\Sigma_{\varepsilon\varepsilon}^{-1}NQ$. Since $N^\prime\Sigma_{\varepsilon\varepsilon}^{-1}N=I_r$, $\boldsymbol{a}\in\mathcal{A}_r$. The shocks $\boldsymbol{a}^\prime\varepsilon$ have impact matrix $NQ$ and signal matrix $\Sigma_{\bar z\varepsilon}\boldsymbol{a}=H^{1/2}Q$. As $Q$ varies, the shocks span the same space, so Assumption~1 continues to hold. Finally, multiplication by $H^{1/2}$ is invertible, such that $\dim\mathcal{F}(H)=\dim O(r)=r(r-1)/2$.
\hfill$\square$\medskip{}

\noindent{\bf Proof of Proposition~\ref{prop:twobranch}.}
Substituting $s_{12}=\tan x$ and $s_{21}=\tan y$ into~(\ref{eq:leakcurve}) gives
\[
\rho=\sin(x+y),\qquad
1-s_{12}s_{21}=\frac{\cos(x+y)}{\cos x\cos y}.
\]
Since $x,y\in(-\pi/2,\pi/2)$, the two solutions for $x+y$ in $(-\pi,\pi)$ are $\varphi$ and $\operatorname{sign}(\rho)\pi-\varphi$. The cosine is positive at the first solution and negative at the second. This gives the two inequalities for $s_{12}s_{21}$.

For $\Delta=\diag(\delta_1,\delta_2)$ with $\delta_i>0$, $\Delta S$ is symmetric and positive definite if and only if $\delta_1s_{12}=\delta_2s_{21}$ and $\delta_1\delta_2(1-s_{12}s_{21})>0$. Since $\rho\ne0$, the two leakage coefficients cannot both be zero. Thus, such a $\Delta$ exists if and only if $0<s_{12}s_{21}<1$.

On the admissible arc $x$ and $y$ have the same sign, so $|y-x|<|\varphi|<\pi/2$. Since $\theta=\sin(y-x)/\sin(x+y)$, we have $y-x=\arcsin(\rho\theta)$. Conversely, each $|\theta|<1$ gives $|y-x|<|\varphi|$ and hence a unique point on this arc. On the high-leakage branch, $|x+y|=\pi-|\varphi|$ and $y-x$ again ranges over $(-|\varphi|,|\varphi|)$.
\hfill$\square$\medskip{}

\noindent{\bf Proof of Proposition~\ref{prop:invariance}.}
Since $\Upsilon(\bar\Phi)=L\Sigma_{\varepsilon\bar z}(\bar\Phi^\prime)^{-1}$, we have
\[
\Theta_h(\bar\Phi)\Upsilon(\bar\Phi)^{-1}
=\Psi_h\Sigma_{\varepsilon\bar z}(\bar\Phi^\prime)^{-1}\bar\Phi^\prime(L\Sigma_{\varepsilon\bar z})^{-1}
=B_h.
\]
Equation~(\ref{eq:decomp}) follows by multiplying both sides by $c_j(\bar\Phi)$.
\hfill$\square$\medskip{}

\noindent{\bf Proof of Corollary~\ref{cor:partial}.}
Let $D=\Sigma_{\varepsilon\bar z}$ and set $x=(\bar\Phi^\prime)^{-1}a$. For every $\bar\Phi\in\mathcal{F}(H)$, the restriction on $x$ is $\Pi Dx=d$ and the response is $e_k^\prime\Psi_hDx$. Since $\Pi D$ has full row rank, a solution $x_0$ exists. If $e_k^\prime\Psi_hD=\lambda^\prime\Pi D$, the response is $\lambda^\prime d$ for every solution. Otherwise, there exists a vector $b$ in the null space of $\Pi D$ with $e_k^\prime\Psi_hDb\ne0$. Then $x_0+tb$ satisfies the restriction for every $t\in\mathbb{R}$ and the response ranges over $\mathbb{R}$.
\hfill$\square$\medskip{}

\begin{lemma}\label{lem:Convex}
Let $H$ be an $r\times r$ symmetric positive definite matrix and $\Lambda_x=\diag(x_1,\ldots,x_r)$. Then the equation $\diag([\Lambda_xH\Lambda_x]^{1/2})=\iota$ has a unique solution with $x_i>0$ for all $i$. The solution is $x_i=e^{y_i^\ast}$, where $y^\ast$ minimizes the strictly convex function
\[
f(y)=\operatorname{tr}\{(e^{\Lambda_y}He^{\Lambda_y})^{1/2}\}-\iota^\prime y,\qquad
\Lambda_y=\diag(y_1,\ldots,y_r).
\]
\end{lemma}

\begin{proof}
Let $G=(e^{\Lambda_y}He^{\Lambda_y})^{1/2}$ and let $\dot G$ be its derivative in direction $d$. With $D=\diag(d_1,\ldots,d_r)$, differentiation gives
\[
G\dot G+\dot G G=DG^2+G^2D.
\]
Premultiplying by $G^{-1}$ and taking traces gives $\operatorname{tr}(\dot G)=\operatorname{tr}(DG)$. Hence $\nabla f(y)=\diag(G)-\iota$ and the first-order condition is the stated equation.

Write $G=Q\Lambda_\kappa Q^\prime$ and $\tilde D=Q^\prime DQ$. In this basis the $(k,l)$ element of $Q^\prime\dot GQ$ is $\tilde D_{kl}(\kappa_k^2+\kappa_l^2)/(\kappa_k+\kappa_l)$. Thus, for $d\ne\mathbf{0}$,
\[
d^\prime\nabla^2 f(y)d=\operatorname{tr}(D\dot G)
=\sum_{k,l}\tilde D_{kl}^2\frac{\kappa_k^2+\kappa_l^2}{\kappa_k+\kappa_l}>0.
\]
Finally, let $m=\lambda_{\min}(H)>0$. Since $G^2\succeq m e^{2\Lambda_y}$, monotonicity of the ordered eigenvalues gives $f(y)\ge\sum_i(\sqrt m\,e^{y_i}-y_i)$. Each summand is bounded below and tends to infinity at either end of the real line. Thus $f$ attains its minimum, which is unique by strict convexity.
\end{proof}

\noindent{\bf Proof of Theorem~\ref{thm:ProxyOasisLeakage}.}
By Theorem~\ref{thm:OptimalBeta}, $\bar\Phi=\Lambda_\alpha S$, and by Lemma~\ref{lem:LinProject} and the symmetry of $S$, $H=\bar\Phi\bar\Phi^\prime=\Lambda_\alpha S^2\Lambda_\alpha$. For $\Lambda_x=\Lambda_\alpha^{-1}$, $\Lambda_xH\Lambda_x=S^2$, whose symmetric square root is $S$ because $S$ is positive definite, and $\diag(S)=\iota$. By Lemma~\ref{lem:Convex} this is the unique positive solution, which proves~(\ref{eq:Lambdaalpha}) and $S=[\Lambda_\alpha^{-1}H\Lambda_\alpha^{-1}]^{1/2}$. With $\Lambda_w=\Lambda_\alpha^{-1}$ and unit-variance composites, the matrix of Theorem~\ref{thm:OASISrecoversRotation} is $M=\bar\Phi^\prime\Lambda_w=S^\prime\Lambda_\alpha\Lambda_\alpha^{-1}=S$, which is symmetric and positive definite. Theorem~\ref{thm:OASISrecoversRotation} applied to $\bar z$ gives $\boldsymbol{a}_\ast=\boldsymbol{a}_0$ and $S=M=V\Lambda_\xi V^\prime$.
\hfill$\square$

\clearpage
\setstretch{1.18}
\pdfbookmark[0]{Online Appendix}{onlineapp}
\begin{center}
{\Large\bfseries Online Appendix}\\[5pt]
{\large Proxy VARs with Cross-Shock Leakage}
\end{center}
\setcounter{section}{0}
\renewcommand{\thesection}{OA.\arabic{section}}
\providecommand{\theHsection}{}
\renewcommand{\theHsection}{OA.\arabic{section}}
\setcounter{equation}{0}
\renewcommand{\theequation}{OA.\arabic{equation}}
\providecommand{\theHequation}{}
\renewcommand{\theHequation}{OA.\arabic{equation}}
\setcounter{table}{0}
\renewcommand{\thetable}{OA.\arabic{table}}
\providecommand{\theHtable}{}
\renewcommand{\theHtable}{OA.\arabic{table}}
\setcounter{figure}{0}
\renewcommand{\thefigure}{OA.\arabic{figure}}
\providecommand{\theHfigure}{}
\renewcommand{\theHfigure}{OA.\arabic{figure}}
\setcounter{lemma}{0}
\renewcommand{\thelemma}{OA.\arabic{lemma}}
\providecommand{\theHlemma}{}
\renewcommand{\theHlemma}{OA.\arabic{lemma}}
\setcounter{proposition}{0}
\renewcommand{\theproposition}{OA.\arabic{proposition}}
\providecommand{\theHproposition}{}
\renewcommand{\theHproposition}{OA.\arabic{proposition}}
\setcounter{corollary}{0}
\renewcommand{\thecorollary}{OA.\arabic{corollary}}
\providecommand{\theHcorollary}{}
\renewcommand{\theHcorollary}{OA.\arabic{corollary}}
\noindent Sections~\ref{oa:proofs} and~\ref{oa:asymptotics} give additional proofs and the large-sample theory. Section~\ref{oa:policy} gives additional results for the model of joint policy choice. Sections~\ref{oa:taxextra} and~\ref{oa:SW} give additional results for the two applications, and Section~\ref{oa:MC} examines the rank diagnostic by simulation.

\section{Proofs}\label{oa:proofs}

\noindent{\bf Proof of Theorem~\ref{thm:ProxyVAR}.}
The map $\boldsymbol a\mapsto\tilde{\boldsymbol a}=C_{\varepsilon\varepsilon}^{1/2}\Lambda_{\sigma_\varepsilon}\boldsymbol a$ is a bijection from $\mathcal A_r$ to the matrices with $r$ orthonormal columns. Since $\operatorname{corr}(\boldsymbol a^\prime\varepsilon,z)\Lambda_w=\tilde{\boldsymbol a}^\prime\Xi$,
\[
g(\boldsymbol a)=\operatorname{tr}(V^\prime\tilde{\boldsymbol a}^\prime U\Lambda_\xi)
=\sum_{j=1}^r \xi_j(\tilde{\boldsymbol a}V e_j)^\prime Ue_j
\le\sum_{j=1}^r\xi_j,
\]
where the inequality follows because both vectors in each inner product have unit norm. Equality holds for $\tilde{\boldsymbol a}=UV^\prime$. If $C_{\varepsilon z}$ has rank $r$, all $\xi_j>0$, so equality requires $\tilde{\boldsymbol a}V e_j=Ue_j$ for every $j$, proving uniqueness.
\hfill$\square$\medskip{}

\noindent{\bf Proof of Corollary~\ref{cor:ProxyVarFOC}.}
We have $\operatorname{var}(u^\ast)=I_r$ and
\[
\operatorname{corr}(u^\ast,z)\Lambda_w=VU^\prime\Xi=V\Lambda_\xi V^\prime.
\]
Let $F=\Lambda_{\sigma_\varepsilon}C_{\varepsilon\varepsilon}^{1/2}$. Then $\Sigma_{\varepsilon\varepsilon}\boldsymbol a_\ast=FUV^\prime$ and
\[
\Sigma_{\varepsilon\varepsilon}\boldsymbol a_\ast\operatorname{cov}(u^\ast,z)
=FU\Lambda_\xi V^\prime\Lambda_w^{-1}\Lambda_{\sigma_z}
=F\Xi\Lambda_w^{-1}\Lambda_{\sigma_z}=\Sigma_{\varepsilon z}.
\]
This proves~(\ref{eq:GMM2pop}).
\hfill$\square$\medskip{}

\noindent{\bf Proof of Lemma~\ref{lem:LinProject}.}
Linear projection gives $\mathbb{E}[\eta]=\mathbf{0}$ and $\mathbb{E}[\eta\varepsilon^\prime]=\mathbf{0}$. Let $(u^\prime,v^\prime)^\prime=A_0^\prime\varepsilon$ with $A_0^\prime\Sigma_{\varepsilon\varepsilon}A_0=I_n$, so $A_0^{-1}=A_0^\prime\Sigma_{\varepsilon\varepsilon}$ and $\varepsilon=\Sigma_{\varepsilon\varepsilon}\boldsymbol a_0u+\Sigma_{\varepsilon\varepsilon}\boldsymbol b_0v$. Then
\[
\Sigma_{Z\varepsilon}=\operatorname{cov}(Z,u)\boldsymbol a_0^\prime\Sigma_{\varepsilon\varepsilon}+\operatorname{cov}(Z,v)\boldsymbol b_0^\prime\Sigma_{\varepsilon\varepsilon}=\boldsymbol\Phi\boldsymbol a_0^\prime\Sigma_{\varepsilon\varepsilon},
\]
the last term vanishing by Assumption~1. Substituting into the projection gives $Z=\mu_Z+\boldsymbol\Phi u+\eta$, and
\[
\Sigma_{Z\varepsilon}\Sigma_{\varepsilon\varepsilon}^{-1}\Sigma_{\varepsilon Z}=\boldsymbol\Phi(\boldsymbol a_0^\prime\Sigma_{\varepsilon\varepsilon}\boldsymbol a_0)\boldsymbol\Phi^\prime=\boldsymbol\Phi\boldsymbol\Phi^\prime.
\]
\hfill$\square$\medskip{}

\noindent{\bf Proof of Theorem~\ref{thm:OASISrecoversRotation}.}
Let $W=C_{\varepsilon\varepsilon}^{1/2}\Lambda_{\sigma_\varepsilon}\boldsymbol a_0$. Then $W^\prime W=I_r$. By Lemma~\ref{lem:LinProject}, $\Sigma_{\varepsilon\bar z}=\Sigma_{\varepsilon\varepsilon}\boldsymbol a_0\bar\Phi^\prime$, such that
\[
\Xi=C_{\varepsilon\varepsilon}^{-1/2}\Lambda_{\sigma_\varepsilon}^{-1}\Sigma_{\varepsilon\bar z}\Lambda_w=WM,\qquad
\Xi^\prime\Xi=M^\prime M.
\]
Since $\Xi$ has full column rank, $UV^\prime=\Xi(\Xi^\prime\Xi)^{-1/2}=WO_M$. Theorem~\ref{thm:ProxyVAR} now gives $\boldsymbol a_\ast=\boldsymbol a_0O_M$. Thus, $\boldsymbol a_\ast=\boldsymbol a_0$ if and only if $O_M=I_r$, or equivalently $M=(M^\prime M)^{1/2}$. In this case $M=(\Xi^\prime\Xi)^{1/2}=V\Lambda_\xi V^\prime$.
\hfill$\square$\medskip{}

\noindent{\bf Proof of Lemma~\ref{lem:ZieInv}.}
By Lemma~\ref{lem:LinProject} and Assumption~3,
\[
\Sigma_{Z_i\varepsilon}\Sigma_{\varepsilon\varepsilon}^{-1}\Sigma_{\varepsilon Z_i}=\sum_{j=1}^r\boldsymbol\phi_{ij}\boldsymbol\phi_{ij}^\prime=\boldsymbol\phi_{ii}\boldsymbol\phi_{ii}^\prime\sum_{j=1}^rs_{ij}^2=s_{i\bullet}^2\boldsymbol\phi_{ii}\boldsymbol\phi_{ii}^\prime.
\]
\hfill$\square$\medskip{}

\noindent{\bf Proof of Theorem~\ref{thm:OptimalBeta}.}
Let $\nu_i=\Sigma_{Z_iZ_i}^{-1/2}\boldsymbol\phi_{ii}$ and write $q=\Sigma_{Z_iZ_i}^{1/2}\beta_i$. The problem in~(\ref{eq:MaxCorrObjective}) is to maximize $q^\prime\nu_i$ subject to $q^\prime q=1$. Since $\nu_i\ne\mathbf{0}$ by Assumption~2, the unique solution is $q=\nu_i/\|\nu_i\|$ and the maximum is $\alpha_i=\|\nu_i\|$. By Lemma~\ref{lem:ZieInv},
\[
G_i=s_{i\bullet}^2\nu_i\nu_i^\prime,\qquad
\lambda_i^\ast=s_{i\bullet}^2\alpha_i^2,\qquad q_i^\ast=\pm\nu_i/\alpha_i.
\]
The first element of $\Sigma_{Z_iZ_i}^{1/2}\nu_i=\boldsymbol\phi_{ii}$ is positive, so $\tau_i q_i^\ast=\nu_i/\alpha_i$. This establishes~(\ref{eq:betaStar}) and~(\ref{eq:lambdaAlphaSq}). Finally, $\operatorname{cov}(\bar z_i,u_j)=\beta_i^{\ast\prime}\boldsymbol\phi_{ij}=s_{ij}\alpha_i$ by Assumption~3.
\hfill$\square$\medskip{}

\noindent{\bf Proof of Proposition~\ref{prop:weightindex}.}
\emph{(i)} If (a) holds, the two constructions in Section~\ref{sec:leakrestrictions} give (b) and (c). Conversely, $D_\Gamma S=\Gamma$ and $D_JS=J$ are symmetric and positive definite, such that (b) and (c) each imply (a). It remains to show that (a) and (d) are equivalent. By Corollary~\ref{cor:ProxyVarFOC}, $\Lambda_w\bar\Phi_\ast=(\Lambda_w H\Lambda_w)^{1/2}\succ0$. Thus $\bar\Phi_\ast$ has positive diagonal and belongs to $\mathcal F_+(H)$. Writing $\bar\Phi_\ast=\Lambda_{\alpha\ast} S_\ast$ gives $\Delta S_\ast\succ0$ symmetric with $\Delta=\Lambda_w\Lambda_{\alpha\ast}$. Conversely, let $\bar\Phi=\Lambda_\alpha S$ be any admissible point. For $\Lambda_w=\Lambda_\alpha^{-1}\Delta$ we have $\Lambda_w\bar\Phi=\Delta S$ symmetric positive definite. Squaring this matrix gives $\Lambda_w H\Lambda_w$, such that $\bar\Phi=\bar\Phi_\ast$. By Proposition~\ref{prop:symmetrizable}, $\Delta$ is unique up to a positive scalar on each connected component of the support graph of $S$. If $S$ is irreducible, the graph is connected.

\emph{(ii)} Normalize $w_1=1$, $w_2=t$ and let $A=\Lambda_w H\Lambda_w$. For a $2\times2$ positive definite matrix the Cayley--Hamilton identity gives
\[
A^{1/2}=\frac{A+\sqrt{\det A}\,I_2}{\sqrt{\operatorname{tr}(A)+2\sqrt{\det A}}}.
\]
Since $A^{1/2}=\Lambda_w\bar\Phi_\ast$, dividing each row by its diagonal element gives, with $d=\sqrt{\det H}$,
\[
s_{12}=\frac{tH_{12}}{H_{11}+td},\qquad
s_{21}=\frac{H_{12}}{tH_{22}+d}.
\]
If $H_{12}=0$ both vanish. Otherwise, substitution into~(\ref{eq:thetadef}) gives the stated expression for $\theta(t)$. The ratio $s_{12}/s_{21}=t(tH_{22}+d)/(H_{11}+td)$ increases strictly from zero to infinity, since its derivative has numerator $dH_{11}+2tH_{11}H_{22}+t^2dH_{22}>0$. Thus $\theta(t)$ decreases strictly from $1$ to $-1$, for either sign of $H_{12}$.

Equivalently, relative to a point with $0<s_{12}s_{21}<1$, the orthogonal factor in Theorem~\ref{thm:OASISrecoversRotation} is a rotation through an angle $\psi\in(-\pi/2,\pi/2)$. Since $\det M>0$, symmetry of $O_M^\prime M$ gives
\[
\tan\psi(t)=\frac{M_{21}-M_{12}}{M_{11}+M_{22}}
=\frac{s_{12}\alpha_1-s_{21}\alpha_2t}{\alpha_1+\alpha_2t}.
\]
Here the loadings are those of the fixed reference point. The angle varies monotonically from $\arctan s_{12}$ to $-\arctan s_{21}$.
\hfill$\square$\medskip{}

\noindent{\bf Proof of Proposition~\ref{prop:symmetrizable}.}
For $\Delta=\diag(\delta_1,\ldots,\delta_r)$, symmetry of $\Delta S$ requires $\delta_i s_{ij}=\delta_j s_{ji}$ for all $i,j$. With $\delta_i>0$, this implies the stated sign restriction. Multiplying the equalities around a cycle and cancelling the $\delta_i$ gives the product restriction.

Conversely, join $i$ and $j$ by an edge if $s_{ij}\ne0$. On each connected component choose an arbitrary positive value at one vertex and set $\delta_j=\delta_i s_{ij}/s_{ji}$ along a spanning tree. The sign restriction gives positive values. Each edge outside the tree completes a cycle, so the product restriction gives $\delta_i s_{ij}=\delta_j s_{ji}$ on that edge as well. This construction also proves uniqueness up to scale on each component. Finally,
\[
\Delta^{1/2}S\Delta^{-1/2}=\Delta^{-1/2}(\Delta S)\Delta^{-1/2}
\]
is symmetric, similar to $S$ and congruent to $\Delta S$, proving the claim about the eigenvalues.
\hfill$\square$\medskip{}

We compute the diagonal scaling in~(\ref{eq:Lambdaalpha}) by minimizing $f$ in Lemma~\ref{lem:Convex} with a safeguarded Newton method and set $\alpha_i=\exp(-y_i^\ast)$. Alternatively, starting at $\alpha_i^{(0)}>0$, one can iterate
\[
\log\alpha_i^{(k+1)}=\log\alpha_i^{(k)}+
\log\bigl[(\Lambda_{\alpha^{(k)}}^{-1}H\Lambda_{\alpha^{(k)}}^{-1})^{1/2}\bigr]_{ii}.
\]
This iteration resembles that of \citet{ArchakovHansen:Correlation} for correlation matrices. Since uniqueness of the minimizer of $f$ does not by itself imply convergence of the iteration, we check the solution against this minimizer.

\section{Large-Sample Theory}\label{oa:asymptotics}

Consider the VAR($p$)
\[
Y_t=\nu+A_1Y_{t-1}+\cdots+A_pY_{t-p}+\varepsilon_t.
\]
Let $\hat{\boldsymbol A}=(\hat\nu,\hat A_1,\ldots,\hat A_p)$ be the least squares estimates, $\hat\varepsilon_t$ the residuals, and $\bar Z_T$ the sample mean of the proxies. Define
\begin{align*}
\hat\Sigma_{\hat\varepsilon\hat\varepsilon}&=T^{-1}\sum_t\hat\varepsilon_t\hat\varepsilon_t^\prime,\qquad
\hat\Sigma_{Z\hat\varepsilon}=T^{-1}\sum_t(Z_t-\bar Z_T)\hat\varepsilon_t^\prime,\\
\hat\Sigma_{ZZ}&=T^{-1}\sum_t(Z_t-\bar Z_T)(Z_t-\bar Z_T)^\prime.
\end{align*}
Let $\hat\vartheta_T$ stack $\operatorname{vec}(\hat{\boldsymbol A})$, $\operatorname{vech}(\hat\Sigma_{\hat\varepsilon\hat\varepsilon})$, $\operatorname{vec}(\hat\Sigma_{Z\hat\varepsilon})$, and $\operatorname{vech}(\hat\Sigma_{ZZ})$, and let $\vartheta_0$ denote the population counterpart. We derive the joint limiting distribution of the estimates in~(\ref{eq:chain}) under symmetric leakage.

\begin{assumpFive}[Sampling and weak dependence]
Let $w_t=(\varepsilon_t^\prime,(Z_t-\mu_Z)^\prime)^\prime$.
\emph{(i)} $Y_t$ is generated by the VAR($p$) above with known lag order and $\det(I_n-A_1z-\cdots-A_pz^p)\ne0$ for all $|z|\le1$;
\emph{(ii)} $\{w_t\}$ is strictly stationary with $\mathbb{E}[\varepsilon_t]=\mathbf{0}$, $\mathbb{E}[\varepsilon_t\varepsilon_s^\prime]=\mathbf{0}$ for $t\ne s$, and $\Sigma_{\varepsilon\varepsilon}$ positive definite;
\emph{(iii)} $\{w_t\}$ is $\alpha$-mixing with mixing coefficients $\alpha_w(h)$ satisfying $\sum_{h=1}^{\infty}\alpha_w(h)^{\delta/(2+\delta)}<\infty$ for some $\delta>0$, and $\mathbb{E}\|w_t\|^{4+2\delta}<\infty$;
\emph{(iv)} for every $j=2,\ldots,8$ and all component indices $a_1,\ldots,a_j$,
\[
\sum_{h_2,\ldots,h_j=-\infty}^{\infty}\bigl|\operatorname{cum}\bigl(w_{a_1,t},w_{a_2,t+h_2},\ldots,w_{a_j,t+h_j}\bigr)\bigr|<\infty ,
\]
\emph{(v)} the asymptotic covariance matrix $\Sigma_\vartheta$ of Lemma~\ref{lem:momclt} is positive definite;
\emph{(vi)} the block length for the moving-block bootstrap satisfies $\ell\to\infty$ and $\ell^3/T\to0$.
\end{assumpFive}

We impose the mixing and moment conditions on the joint process of innovations and proxies, as in \citet{BruggemannJentschTrenkler:2016} and \citet{JentschLunsford:2022}. We use part (iii) and the summability of the cumulants up to order four in part (iv) for the central limit theorem. The higher-order cumulants in part (iv) are used for consistency of the bootstrap. These conditions allow for conditional heteroskedasticity.

\begin{assumpSix}[Regularity]
At the population second moments the following conditions hold.
\emph{(i)} for each $i=1,\ldots,r$, $\Sigma_{Z_iZ_i}$ is positive definite, $\lambda_1(G_i)>0$, $\lambda_1(G_i)>\lambda_2(G_i)$ when $k_i>1$, and the anchor loading of its principal eigenvector $q_i^\ast$ satisfies $[\Sigma_{Z_iZ_i}^{1/2}q_i^\ast]_1\ne0$;
\emph{(ii)} $H$ is positive definite;
\emph{(iii)} $C_{\varepsilon\bar z}$ has full column rank $r$.
\end{assumpSix}

Under Assumptions~1--4 with $\alpha_i>0$, $G_i$ has rank one and its nonzero eigenvalue is $\lambda_i^\ast=s_{i\bullet}^2\alpha_i^2$. The first element of $\Sigma_{Z_iZ_i}^{1/2}q_i^\ast$ is $\pm[\boldsymbol\phi_{ii}]_1/\alpha_i$, which is nonzero by Assumption~2. Moreover, $H=\Lambda_\alpha S^2\Lambda_\alpha\succ0$ and $\Sigma_{\varepsilon\bar z}=\Sigma_{\varepsilon\varepsilon}\boldsymbol a_0 S\Lambda_\alpha$ has rank $r$. Thus, Assumption~6 makes explicit the regularity conditions used in the proof. We do not require distinct singular values to estimate the rotation.

\begin{proposition}[Joint limiting distribution]\label{prop:chainasy}
Let Assumptions~1--6 hold with $\alpha_i>0$ for all $i$. For a fixed $\bar h$, let $\hat h_T$ stack the entries of
\[
(\hat\beta_i^\ast,\hat\lambda_i^\ast,\hat\alpha_i)_{i=1}^r,\quad
\hat S,\quad\hat{\boldsymbol a}_\ast,\quad
\hat\Theta_0,\ldots,\hat\Theta_{\bar h},
\]
and let $h_0$ be the corresponding population vector, with $\boldsymbol a_\ast=\boldsymbol a_0$ and $\Theta_h=\Psi_h\Sigma_{\varepsilon\varepsilon}\boldsymbol a_0$.
\begin{enumerate}[label=\textup{(\roman*)},leftmargin=2.4em]
\item There are an open neighborhood $\mathcal N$ of $\vartheta_0$ and a real-analytic $f$ on $\mathcal N$ with $f(\vartheta_0)=h_0$ such that $\hat h_T=f(\hat\vartheta_T)$ on an event of probability tending to one, and $\hat h_T\overset{p}{\rightarrow}h_0$.
\item $\sqrt T (\hat h_T-h_0)\overset{d}{\rightarrow}N(\mathbf 0,\Omega)$, where $\Omega=J_f \Sigma_\vartheta J_f^\prime$, $J_f=\partial f(\vartheta_0)/\partial\vartheta^\prime$, and $\Sigma_\vartheta$ is as in Lemma~\ref{lem:momclt}.
\item Let $\hat h_T^\ast$ be recomputed on residual-based moving-block bootstrap samples generated as in \citet{JentschLunsford:2019}, with block length as in Assumption~5(vi). Then $\sqrt T (\hat h_T^\ast-\hat h_T)$ converges weakly to $N(\mathbf 0,\Omega)$ in probability, conditionally on the data.
\end{enumerate}
\end{proposition}

\begin{corollary}[Smooth functionals and bootstrap intervals]\label{cor:smoothfun}
Under the assumptions of Proposition~\ref{prop:chainasy}, let $g$ be continuously
differentiable at $h_0$ with $\omega_g^2\equiv\nabla g(h_0)^\prime \Omega \nabla g(h_0)>0$.
Then $\sqrt T (g(\hat h_T)-g(h_0))\overset{d}{\rightarrow}N(0,\omega_g^2)$, and the equal-tailed
moving-block bootstrap intervals for $g(h_0)$, in both the percentile and the Hall (basic) form,
have asymptotic coverage $1-a$. If the eigenvalues of $S$ are distinct, the result also applies to each estimated singular value of $\hat{\bar\Xi}$ with positive asymptotic variance.
\end{corollary}

\noindent Examples include the off-diagonal elements of $S$, the signal strengths $\alpha_i^2$, and the normalized responses in~(\ref{eq:decomp}) when the normalizing impact is nonzero. The variance condition excludes, for instance, the diagonal elements of $\hat S$, which equal one by construction.

The result is pointwise for fixed positive $\alpha_i$. It need not give an accurate approximation when a proxy is weak \citep{MontielOleaPaceSuriach:2021} or when the policy block is nearly singular (Section~\ref{sec:weakIV_sub}). The intervals describe sampling variation under the maintained restriction on leakage.

\subsection*{Auxiliary results and proofs}

\begin{lemma}[Sample moments]\label{lem:momclt}
Under Assumption~5(i)--(iv),
(a) $\sqrt T (\hat\vartheta_T-\vartheta_0)\overset{d}{\to}N(\mathbf 0,\Sigma_\vartheta)$ for a finite positive semidefinite $\Sigma_\vartheta$.
If in addition $\ell\to\infty$ with $\ell^3/T\to0$, then
(b) the moving-block bootstrap analogue $\hat\vartheta_T^\ast$, generated and recentered as in \citet{JentschLunsford:2019}, satisfies, conditionally on the data, $\sqrt T (\hat\vartheta_T^\ast-\hat\vartheta_T)\Rightarrow N(\mathbf 0,\Sigma_\vartheta)$ in probability.
\end{lemma}

\begin{proof}
For the VAR coefficients and the residual covariances, see \citet{BruggemannJentschTrenkler:2016}. Theorems~2.1 and~4.1 of \citet{JentschLunsford:2022} give the joint limit and the corresponding bootstrap result including the proxy--residual covariances. We also require the covariance matrix of the proxies. Write $Z_t^c=Z_t-\mu_Z$. Then
\[
\hat\Sigma_{ZZ}-\Sigma_{ZZ}
=T^{-1}\sum_t\{Z_t^c Z_t^{c\prime}-\Sigma_{ZZ}\}
-(\bar Z_T-\mu_Z)(\bar Z_T-\mu_Z)^\prime .
\]
The last term is $O_p(T^{-1})$. The first adds contemporaneous products of components of $w_t$ to the vector of products in the joint central limit theorem. The same mixing and moment bounds apply to every linear combination of the enlarged vector. No adjustment for estimation of the VAR coefficients enters this additional term.

The residuals and proxies are resampled jointly. The additional products therefore use the same blocks and their cross covariances with the original products enter the bootstrap covariance. The cumulant summability in Assumption~5(iv) applies to these products as in the proof of Theorem~4.1 of \citet{JentschLunsford:2022}. With the same recentering, the contribution from estimating the proxy mean is $O_{p^\ast}(T^{-1})$ in probability. The two claims follow by the Cram\'er--Wold device.
\end{proof}

\begin{lemma}[Matrix operations]\label{lem:matrixmaps}
Matrix inversion on nonsingular matrices, the principal square root on symmetric positive definite matrices, and the map from a covariance matrix with positive diagonal to standard deviations and correlations are real analytic.
\end{lemma}

\begin{proof}
For inversion use the cofactor formula. For the square root, let $X=M^{1/2}\succ0$. The derivative of $X^2-M$ with respect to $X$ maps $L$ to $XL+LX$. This map is invertible since the spectra of $X$ and $-X$ are disjoint \citep[Theorem~2.4.4.1]{HornJohnson:2013}. The analytic implicit function theorem gives the result, with the derivative in direction $E$ determined by $XL+LX=E$; see also \citet[Ch.~6]{Higham:2008} and \citet{MagnusNeudecker88}. Standard deviations and correlations follow by composition.
\end{proof}

\begin{lemma}[Principal eigenpair at a simple eigenvalue]\label{lem:eigsmooth}
Let $G_0$ be symmetric with largest eigenvalue $\lambda_1(G_0)$ simple, and let $q_0$ be a corresponding unit eigenvector. Fix any $s$ with $s^\prime q_0\ne0$. Then there is a neighborhood of $G_0$ on which $\lambda_{\max}(G)$ and the unit eigenvector $q(G)$ normalized by $\operatorname{sign}(s^\prime q(G))=\operatorname{sign}(s^\prime q_0)$ are analytic, with $(\lambda_{\max},q)(G_0)=(\lambda_1(G_0),q_0)$.
\end{lemma}

\begin{proof}
Consider $(G-\lambda I)q=\mathbf{0}$ and $(q^\prime q-1)/2=0$. A vector $(v^\prime,c)^\prime$ in the null space of the Jacobian with respect to $(q,\lambda)$ at the solution satisfies
\[
(G_0-\lambda_1 I)v=cq_0,\qquad q_0^\prime v=0.
\]
Premultiplication by $q_0^\prime$ gives $c=0$, and simplicity of the eigenvalue gives $v=\mathbf{0}$. The analytic implicit function theorem now applies. By continuity the eigenvalue remains the largest and the sign restriction continues to hold in a neighborhood of $G_0$. See also \citet{Magnus:1985}.
\end{proof}

\begin{lemma}[Diagonal scaling]\label{lem:fpsmooth}
The positive solution $\Lambda_\alpha(H)$ to~(\ref{eq:Lambdaalpha}) is analytic in $H$ for $H\succ0$.
\end{lemma}

\begin{proof}
Let $y_i=-\log\alpha_i$. By Lemma~\ref{lem:matrixmaps},
\[
F(y,H)=\diag\{(e^{\Lambda_y}He^{\Lambda_y})^{1/2}\}-\iota
\]
is analytic. Its Jacobian with respect to $y$ is the positive definite Hessian in Lemma~\ref{lem:Convex}. The unique zero $y^\ast(H)$ is therefore locally analytic at every $H\succ0$, as is $\alpha_i(H)=\exp(-y_i^\ast(H))$.
\end{proof}

\begin{lemma}[Orthogonal polar factor]\label{lem:polar}
If $\Xi=U\Lambda_\xi V^\prime$ has full column rank, the polar factor $P(\Xi)=UV^\prime$ is analytic in $\Xi$, also at repeated singular values.
\end{lemma}

\begin{proof}
Since $\Xi^\prime\Xi=V\Lambda_\xi^2V^\prime\succ0$, we have $P(\Xi)=\Xi(\Xi^\prime\Xi)^{-1/2}$. Apply Lemma~\ref{lem:matrixmaps}.
\end{proof}

\noindent{\bf Proof of Proposition~\ref{prop:chainasy}.}
We show that each step of~(\ref{eq:chain}) is analytic in a neighborhood of $\vartheta_0$. By Lemma~\ref{lem:matrixmaps}, $\hat G_i$ is analytic in the sample moments. For $k_i>1$ use Lemma~\ref{lem:eigsmooth} with $s=\Sigma_{Z_iZ_i}^{1/2}e_1$. By Assumption~6(i), $s^\prime q_i^\ast\ne0$, so replacing $s$ by its sample counterpart leaves the sign unchanged in a neighborhood of the population moments. Thus $\hat\lambda_i^\ast$ and $\hat\beta_i^\ast$ in~(\ref{eq:betaStar}) are analytic. For $k_i=1$ the eigenvalue is the sole entry of $\hat G_i$ and the weight is the reciprocal of the sample standard deviation.

Let $\hat B=\diag(\hat\beta_1^\ast,\ldots,\hat\beta_r^\ast)$ denote the block diagonal matrix of weights. Then
\[
\hat H=\hat B^\prime\hat\Sigma_{Z\hat\varepsilon}
\hat\Sigma_{\hat\varepsilon\hat\varepsilon}^{-1}\hat\Sigma_{\hat\varepsilon Z}\hat B,\qquad
\hat C_{\varepsilon\bar z}=\hat\Lambda_{\sigma_\varepsilon}^{-1}\hat\Sigma_{\hat\varepsilon Z}\hat B,
\]
since the composites have unit sample variance. By Assumption~6(ii) and Lemmas~\ref{lem:matrixmaps} and~\ref{lem:fpsmooth}, the maps to $\hat\Lambda_\alpha$ and $\hat S$ are analytic. Write
\[
\hat{\bar\Xi}=\hat C_{\varepsilon\varepsilon}^{-1/2}\hat C_{\varepsilon\bar z}\hat\Lambda_\alpha^{-1},\qquad
\hat{\boldsymbol a}_\ast=\hat\Lambda_{\sigma_\varepsilon}^{-1}\hat C_{\varepsilon\varepsilon}^{-1/2}P(\hat{\bar\Xi}).
\]
Assumption~6(iii) gives full column rank at the population moments, so Lemma~\ref{lem:polar} applies. Each $\hat\Psi_h$ is a polynomial in the VAR coefficients \citep[Section~2.1.2]{Lutkepohl2005}, which proves analyticity of the map $f$ to $\hat h_T$.

Theorems~\ref{thm:OptimalBeta} and~\ref{thm:ProxyOasisLeakage} give $f(\vartheta_0)=h_0$. By Lemma~\ref{lem:momclt}(a), $\hat\vartheta_T$ belongs to the neighborhood with probability tending to one. Continuity yields (i), and
\[
\sqrt T(\hat h_T-h_0)=J_f\sqrt T(\hat\vartheta_T-\vartheta_0)+o_p(1)
\]
gives (ii). The derivative includes the estimation of $\hat B$. Applying the bootstrap delta method \citep[Theorem~23.5]{vanderVaart:1998} to Lemma~\ref{lem:momclt}(b) gives (iii).
\hfill$\square$\medskip{}

\noindent{\bf Proof of Corollary~\ref{cor:smoothfun}.}
The delta method gives the stated limit and its conditional bootstrap counterpart. Since $\omega_g^2>0$, the limiting normal distribution has a continuous, strictly increasing distribution function. The conditional quantiles of the centered and scaled bootstrap statistic therefore converge in probability to the normal quantiles. Symmetry of the limit gives the same asymptotic coverage for the percentile and Hall intervals.

Finally, $(\hat{\bar\Xi}^\prime\hat{\bar\Xi})^{1/2}=\hat S$, so the singular values of $\hat{\bar\Xi}$ are the eigenvalues of $\hat S$. The implicit function argument of Lemma~\ref{lem:eigsmooth} applies to each simple eigenvalue.
\hfill$\square$

\section{Joint Policy Choice}\label{oa:policy}

\noindent{\bf Proof of Proposition~\ref{prop:jointpolicy}.}
Differentiating $\nabla C(x(u))=u$ at $u=\mathbf{0}$ gives $\nabla^2 C(x_0)J=I_r$. Thus, $J=[\nabla^2 C(x_0)]^{-1}$ is symmetric positive definite. Since $\operatorname{var}(u)=I_r$ and $\operatorname{cov}(u,v)=\mathbf{0}$, we have $K=\operatorname{cov}(m,u)=J$ and $\operatorname{cov}(m,v)=\mathbf{0}$. Equation~(\ref{eq:latentPhi}) gives $S=D_J^{-1}J$, and the last statement follows from the symmetry of $J$.
\hfill$\square$\medskip{}

For quadratic $C$ we have $m=x(u)-x_0$. More generally, $m$ is the first-order term in the expansion of $x(u)$ about $\mathbf{0}$. For $\Lambda_g=\diag(g_1,\ldots,g_r)$, the signal matrices are
\[
\Phi=\Lambda_g J,\qquad
\bar\Phi=\Lambda_{\sigma_z}^{-1}\Phi=\Lambda_\alpha S,\qquad
\Lambda_\alpha=\Lambda_{\sigma_z}^{-1}\Lambda_g D_J.
\]

For the converse in Section~\ref{sec:leakrestrictions}, let $\Delta S$ be symmetric and positive definite for a positive diagonal matrix $\Delta$ and take $C(x)=\tfrac{1}{2}(x-x_0)^\prime(\Delta S)^{-1}(x-x_0)$. Then $x(u)=x_0+\Delta Su$, such that $J=\Delta S$. Since $S$ has unit diagonal, $D_J=\Delta$ and $D_J^{-1}J=S$. A symmetric positive definite $S$ corresponds to $\Delta=I_r$.

For $J_{ij}\ne0$, the two leakage coefficients are equal if and only if $J_{ii}=J_{jj}$. Thus, for $S$ to be symmetric, equality of the own responses is required only within each connected component of the graph with an edge between $i$ and $j$ whenever $J_{ij}\ne0$.

\section{Additional Results for the Tax Application}\label{oa:taxextra}

We use the data of \citet{MertensRavn:2013} distributed with the replication files of \citet{MertensRavn:2019}. The sample starts in 1950:Q1, and we use the first four observations as initial conditions for the VAR in Section~\ref{sec:MRempirical}. For each narrative series we subtract the mean of its nonzero observations from these observations, leaving zeros unchanged. We standardize the resulting proxies and use the divisor $T=224$ in the sample covariances.

The bootstrap resamples the centered series, as in the implementation of \citet{MertensRavn:2019}, and treats the means of the nonzero observations as fixed. Let $X_{it}$ denote the raw series and let $\hat\mu_i$ be the mean of its nonzero observations, with population counterpart $\mu_i$. Replacing $\mu_i$ by $\hat\mu_i$ adds
\[
-(\hat\mu_i-\mu_i)\frac{1}{T}\sum_{t=1}^{T}1_{\{X_{it}\ne0\}}\hat\varepsilon_t
\]
to the sample covariance between the innovations and proxy~$i$. This term is of second order if $\mathbb{E}[1_{\{X_{it}\ne0\}}\varepsilon_t]=\mathbf{0}$. The bootstrap intervals and the Anderson--Rubin statistics in the paper do not account for it.

In the last column of Table~\ref{tab:tax_blocklength} we instead resample the raw series and recompute the means in each bootstrap sample. With one exception the $68\%$ intervals become shorter. For the PI cut with the CI rate held fixed, the interval changes from $[-0.88,7.41]$ to $[0.19,4.87]$ and no longer includes zero. The corresponding $95\%$ interval, $[-11.7,14.7]$, does include zero. For the difference between the published and symmetric responses to the PI shock, the $90\%$ interval is $[-1.14,3.78]$, compared with $[-3.34,7.21]$ in Section~\ref{sec:MRempirical}. The $p$-value for $H_{12}=0$ is unchanged.

For the Anderson--Rubin statistic we can account for the estimated means in the long-run covariance matrix. Let $\hat z_{it}$ be the centered proxy and write $e_t(b)=y_t-x_t^\prime b$. In the estimate of $\Omega(b)$ we replace $\check z_{it}e_t(b)$ by $\check z_{it}e_t(b)-\hat z_{it}\bar e_i(b)$, where $\bar e_i(b)$ is the mean of $e_t(b)$ over the quarters with $X_{it}\ne0$. For the hypothesis that both responses of GDP are zero, the statistic is then $6.24$ ($p=0.044$) with a bandwidth of four quarters, and the $p$-values for bandwidths of $0$, $8$, and $19$ quarters range from $0.034$ to $0.051$. The limits of the statistic along the two axes are $3.80$ and $2.15$, such that both projections of the joint $95\%$ confidence set remain unbounded.

\citet{MertensRavn:2013} use an upper triangular decomposition of the covariance matrix of the cyclically adjusted tax-rate innovations for the PI shock and a lower triangular decomposition for the CI shock. Let $\Theta_0$ denote the two impact columns for either decomposition, with shocks scaled to unit variance. Since $\Sigma_{\varepsilon\bar z}=\Theta_0\bar\Phi^\prime$ and $\Theta_0^\prime\Sigma_{\varepsilon\varepsilon}^{-1}\Theta_0=I_2$, we obtain the loadings from
\[
\bar\Phi^\prime=\Theta_0^\prime\Sigma_{\varepsilon\varepsilon}^{-1}\Sigma_{\varepsilon\bar z}.
\]
Dividing each row of $\bar\Phi$ by its diagonal element gives $(s_{12},s_{21})=(-0.388,1.087)$ for the PI rotation and $(-0.314,0.952)$ for the CI rotation. By~(\ref{eq:thetadef}), these correspond to $\theta=2.11$ and $\theta=1.98$, respectively, and both points lie on the low-leakage branch outside the admissible arc. The cyclical adjustment is determined before the two shocks are separated. We can therefore reproduce either column by imposing the corresponding changes in the cyclically adjusted rates under any rotation, as in Section~\ref{sec:invariance}.

The restriction in~(\ref{eq:recordbound}) can be evaluated along the admissible arc. For $-1<\theta<1$, let $G(\theta)=\diag(1+\theta,1-\theta)S(\theta)$, which is symmetric and positive definite. By~(\ref{eq:thetaratio}), $\Gamma=cG(\theta)$ for some $c>0$. With $R(\theta)=\bar\Phi(\theta)^\prime\Sigma_{\bar z\bar z}^{-1}\bar\Phi(\theta)$, there is a $c$ that satisfies both inequalities in~(\ref{eq:recordbound}) if and only if
\[
\lambda_{\max}\bigl(G(\theta)^{-1/2}R(\theta)G(\theta)^{-1/2}\bigr)\le\frac{1}{\lambda_{\max}(G(\theta))}.
\]
The sample correlation between the two proxies is $0.382$, and the condition holds for $\theta$ between $-0.886$ and $0.946$.

The ranges in Table~\ref{tab:sensitivity_band} do not extend to the full identified set. To see this, let $N=\Sigma_{\varepsilon\bar z}H^{-1/2}$ and $\Theta_0=NQ$, where $Q\in O(2)$. Choose the first column of $Q$ orthogonal to the PI tax-rate row of $N$. The first shock then has no impact on the PI rate. Orienting the columns of $\bar\Phi=H^{1/2}Q$ to give positive diagonal elements, we obtain $(\bar\Phi_{11},\bar\Phi_{22})=(0.031,0.094)$ and $(s_{12},s_{21})=(7.96,-1.52)$. Since its impact on GDP is nonzero, the GDP response normalized to a one-point cut in the PI rate tends to opposite infinities as we approach this rotation from opposite sides. In contrast, the response to a given tax mix is unchanged.

For Table~\ref{tab:tax_influence} we keep the full sample of VAR innovations. In the first calculation we set the two centered proxy observations for the indicated quarter to zero. In the second we first set the raw entries to zero and then recompute the means of the remaining nonzero observations. Thus, the second calculation also changes the proxy values for other quarters. The last row omits both observations attributed to the Tax Reform Act of 1986.

\begin{table}[!htbp]
    \caption{Influence of Narrative Quarters on the Impact GDP Responses}
    \label{tab:tax_influence}
    \centering
    \setlength{\tabcolsep}{3.5pt}
    \begin{tabular*}{\textwidth}{@{\extracolsep{\fill}}l cc cccc cc@{}}
        \toprule
        & \multicolumn{2}{c}{Proxy values} & \multicolumn{4}{c}{Centered entries set to zero} & \multicolumn{2}{c}{Raw entries removed} \\
        \cmidrule(lr){2-3}\cmidrule(lr){4-7}\cmidrule(lr){8-9}
        & & & \multicolumn{2}{c}{Other rate fixed} & \multicolumn{2}{c}{Named PI shock} & \multicolumn{2}{c}{Other rate fixed} \\
        \cmidrule(lr){4-5}\cmidrule(lr){6-7}\cmidrule(lr){8-9}
        Quarter & $z_{\mathrm{PI}}$ & $z_{\mathrm{CI}}$ & PI cut & CI cut & Symm. & Publ. & PI cut & CI cut \\
        \midrule
        None & & & $1.59$ & $0.50$ & $0.45$ & $1.41$ & $1.59$ & $0.50$ \\
        \midrule
        1954:Q3 & $0.00$ & $-0.85$ & $1.57$ & $0.49$ & $0.46$ & $1.42$ & $1.56$ & $0.49$ \\
        1962:Q3 & $0.00$ & $-1.43$ & $1.55$ & $0.48$ & $0.41$ & $1.43$ & $1.54$ & $0.47$ \\
        1962:Q4 & $0.00$ & $-0.66$ & $1.63$ & $0.54$ & $0.42$ & $1.40$ & $1.63$ & $0.53$ \\
        1964:Q2 & $-1.09$ & $-1.48$ & $4.29$ & $0.29$ & $2.19$ & $4.46$ & $4.18$ & $0.33$ \\
        1967:Q3 & $0.00$ & $-1.03$ & $1.56$ & $0.49$ & $0.42$ & $1.32$ & $1.56$ & $0.48$ \\
        1971:Q1 & $0.00$ & $-2.70$ & $1.16$ & $0.22$ & $0.66$ & $1.14$ & $1.14$ & $0.21$ \\
        1972:Q1 & $-0.15$ & $-0.81$ & $1.35$ & $0.45$ & $0.32$ & $1.25$ & $1.31$ & $0.45$ \\
        1976:Q4 & $+0.40$ & $+1.25$ & $1.38$ & $0.48$ & $0.35$ & $1.31$ & $1.44$ & $0.47$ \\
        1977:Q3 & $-0.07$ & $-0.05$ & $1.62$ & $0.50$ & $0.46$ & $1.43$ & $1.61$ & $0.50$ \\
        1979:Q1 & $-0.53$ & $-1.97$ & $1.47$ & $0.49$ & $0.44$ & $1.28$ & $1.37$ & $0.51$ \\
        1981:Q3 & $+0.11$ & $-1.43$ & $1.49$ & $0.37$ & $0.56$ & $1.44$ & $1.49$ & $0.36$ \\
        1984:Q3 & $+0.46$ & $+1.80$ & $0.98$ & $0.42$ & $0.31$ & $1.14$ & $1.02$ & $0.40$ \\
        1986:Q4 & $0.00$ & $+8.16$ & $-2.40$ & $-2.14$ & $0.03$ & $1.11$ & $-0.51$ & $-0.89$ \\
        1987:Q1 & $+0.08$ & $0.00$ & $1.57$ & $0.51$ & $0.44$ & $1.36$ & $1.58$ & $0.50$ \\
        1988:Q1 & $+0.30$ & $+2.68$ & $1.56$ & $0.49$ & $0.48$ & $1.37$ & $1.63$ & $0.49$ \\
        1991:Q1 & $+0.58$ & $+1.01$ & $1.17$ & $0.52$ & $0.22$ & $0.83$ & $1.25$ & $0.49$ \\
        1993:Q3 & $+0.71$ & $0.00$ & $1.29$ & $0.59$ & $0.28$ & $1.40$ & $1.42$ & $0.55$ \\
        2003:Q3 & $-0.80$ & $-2.50$ & $2.61$ & $0.59$ & $1.13$ & $1.97$ & $2.22$ & $0.61$ \\
        \midrule
        1986:Q4, 1987:Q1 & & & $-2.38$ & $-2.14$ & $0.02$ & $1.02$ & $-0.55$ & $-0.89$ \\
        \bottomrule
    \end{tabular*}
    \begin{minipage}{\textwidth}
    \vspace{0.5em}
    \footnotesize\textit{Notes:} Impact responses of real GDP, in percent, to a one-point tax cut when the narrative information in the stated quarter is omitted. The proxies are the narrative series of \citet{MertensRavn:2013} after subtracting the mean of their nonzero observations, and $z_{\mathrm{PI}}$ and $z_{\mathrm{CI}}$ are their values in the quarter. These values are centered and rounded, such that their signs and zeros need not coincide with those of the raw narrative changes. In the columns headed ``Centered entries set to zero'' both proxy entries in the quarter are set to zero. In the columns headed ``Raw entries removed'' the quarter is removed from the raw narrative series, which are then centered again on their remaining nonzero observations. ``Symm.'' and ``Publ.'' are the named personal income tax shocks under symmetric leakage and under the published restriction. The VAR coefficients and residuals are held at their full-sample values. The last row omits the two narrative observations attributed to the Tax Reform Act of 1986.
    \end{minipage}
\end{table}

For the bootstrap intervals, let $q_p$ be the $p$-quantile of the bootstrap estimates of $\vartheta$. The Hall interval with coverage $1-a$ is $[2\hat\vartheta-q_{1-a/2},2\hat\vartheta-q_{a/2}]$. The first three columns of Table~\ref{tab:tax_blocklength} give the intervals for three block lengths. For the PI cut, the $68\%$ interval for the published GDP response excludes zero for each block length, whereas the intervals for the symmetric response and the response holding the CI rate fixed include zero in all three cases. For the CI cut the lower endpoint changes sign for three of the four estimates when we increase the block length from $19$ to $26$.

\begin{table}[!htbp]
    \caption{Sensitivity of the Bootstrap Intervals}
    \label{tab:tax_blocklength}
    \centering
    \setlength{\tabcolsep}{3pt}
    \begin{tabular*}{\textwidth}{@{\extracolsep{\fill}}l ccc c@{}}
        \toprule
        & \multicolumn{3}{c}{Centering fixed} & Recomputed \\
        \cmidrule(lr){2-4}\cmidrule(l){5-5}
        Impact GDP response & $\ell=12$ & $\ell=19$ & $\ell=26$ & $\ell=19$ \\
        \midrule
        Published PI shock & $[0.51,2.87]$ & $[0.29,3.23]$ & $[0.35,3.63]$ & $[0.80,3.31]$ \\
        Own-proxy PI shock & $[-0.22,1.55]$ & $[-0.67,1.83]$ & $[-0.83,2.73]$ & $[-0.33,2.00]$ \\
        Symmetric PI shock & $[-0.49,1.39]$ & $[-0.85,1.56]$ & $[-1.11,1.82]$ & $[-0.58,1.55]$ \\
        PI cut, CI rate fixed & $[-0.14,6.54]$ & $[-0.88,7.41]$ & $[-1.26,7.83]$ & $[0.19,4.87]$ \\
        Published CI shock & $[0.13,1.02]$ & $[0.07,0.97]$ & $[-0.04,0.93]$ & $[0.33,1.41]$ \\
        Own-proxy CI shock & $[0.25,3.54]$ & $[0.25,3.65]$ & $[0.22,3.64]$ & $[0.53,2.80]$ \\
        Symmetric CI shock & $[0.02,3.28]$ & $[0.01,3.31]$ & $[-0.03,2.76]$ & $[0.41,2.47]$ \\
        CI cut, PI rate fixed & $[0.13,2.48]$ & $[0.05,2.46]$ & $[-0.11,2.22]$ & $[0.31,1.95]$ \\
        Published minus symmetric & $[0.33,2.11]$ & $[0.38,2.25]$ & $[0.45,2.36]$ & $[0.85,2.31]$ \\
        \midrule
        $H_{12}$, $95\%$ interval & $[-0.094,0.050]$ & $[-0.069,0.050]$ & $[-0.060,0.050]$ & $[-0.067,0.050]$ \\
        Sign change of $\det$ & $0.371$ & $0.364$ & $0.363$ & $0.390$ \\
        \bottomrule
    \end{tabular*}
    \begin{minipage}{\textwidth}
    \vspace{0.5em}
    \footnotesize\textit{Notes:} $68\%$ moving-block bootstrap intervals in the Hall form for the impact response of real GDP, in percent, to a one-point tax cut, with 10{,}000 replications for each block length $\ell$ and the same seed. The first three columns treat the means of the nonzero narrative observations as fixed. In the last column we resample the raw narrative series and recompute the means in each bootstrap sample. ``Published minus symmetric'' is the difference between the two named personal income tax shocks, computed from the same draws. The last two rows report the $95\%$ interval for $H_{12}$ and the share of draws in which the determinant of the policy block $[\Sigma_{\varepsilon\bar z}]_{\mathcal P}$ has the opposite sign of its full-sample value.
    \end{minipage}
\end{table}

We evaluate the Anderson--Rubin statistic on a grid in $(\gamma_{\mathrm{PI}},\gamma_{\mathrm{CI}})$, using $b=-(\gamma_{\mathrm{PI}},\gamma_{\mathrm{CI}})^\prime$ for the two tax cuts in Figure~\ref{fig:ar_set}. As in Section~\ref{sec:weakIV_sub}, let $\check z_t$ be the residuals from projecting the proxies on the VAR regressors. With $y_t$ and $x_t$ denoting the residuals for GDP and the two tax rates, respectively, write the moment vector in~(\ref{eq:ARstat}) as
\[
g_t(b)=\check z_t y_t-\check z_t x_t^\prime b.
\]
The estimated long-run covariance of $g_t(b)$ is a quadratic function of $b$. We therefore need only compute the Bartlett covariance matrix of $(y_t,x_t^\prime)^\prime\otimes\check z_t$ once. For $b=b_0+\tau d$, $g_t(b)/\tau$ tends to $-\check z_t x_t^\prime d$ as $|\tau|\to\infty$, which gives the limit $\mathrm{AR}_\infty(d)$ in Section~\ref{sec:weakIV_sub}.

The rank statistic in Section~\ref{sec:weakIV_sub} minimizes $\mathrm{AR}_\infty(d)$ over unit vectors $d$. Let $D=\mathbb E[\check z_t x_t^\prime]$ denote the population moment, with $\check z_t$ and $x_t$ now defined by population projections, and let $\hat D$ be its sample counterpart. Then
\[
J_T=\min_{\|d\|=1}\mathrm{AR}_\infty(d)
=\min_{\|d\|=1}T(\hat Dd)^\prime\hat\Omega_d^{-1}(\hat Dd).
\]
If $D$ has reduced rank, $Dd_0=\mathbf{0}$ for some unit vector $d_0$. Since $J_T\le\mathrm{AR}_\infty(d_0)$, the $\chi_r^2$ critical value gives a conservative test whenever the statistic at $d_0$ has a $\chi_r^2$ limit.

Suppose now that $\operatorname{rank}(D)=r-1$, $\sqrt T(\hat D-D)=O_p(1)$ and $\sqrt T\hat Dd_0\overset{d}{\to}Z\sim N(\mathbf{0},\Omega_{d_0})$. Suppose also that $\hat\Omega_d$ converges uniformly on the unit sphere to a continuous positive definite $\Omega_d$. Let the columns of $P$ be an orthonormal basis for the orthogonal complement of $d_0$. Choose the sign of a minimizer $\hat d$ such that $\hat d^\prime d_0\ge0$. Since $J_T=O_p(1)$, $D\hat d=O_p(T^{-1/2})$. The matrix $DP$ has rank $r-1$, so $P^\prime\hat d=O_p(T^{-1/2})$ and $\hat d=d_0+O_p(T^{-1/2})$.

For $d=(d_0+Pv/\sqrt T)/\|d_0+Pv/\sqrt T\|$ we have $\sqrt T\hat Dd=\sqrt T\hat Dd_0+DPv+o_p(1)$ uniformly for bounded $v$. The minimizing $v$ is bounded in probability. Consequently,
\[
J_T\overset{d}{\longrightarrow}\min_{v\in\mathbb R^{r-1}}
\|\Omega_{d_0}^{-1/2}(Z+DPv)\|^2\sim\chi_1^2,
\]
since the minimum is the squared length of the projection of a standard normal vector onto the one-dimensional orthogonal complement of the columns of $\Omega_{d_0}^{-1/2}DP$.

\begin{figure}[!htbp]
    \centering
    \includegraphics[width=\textwidth]{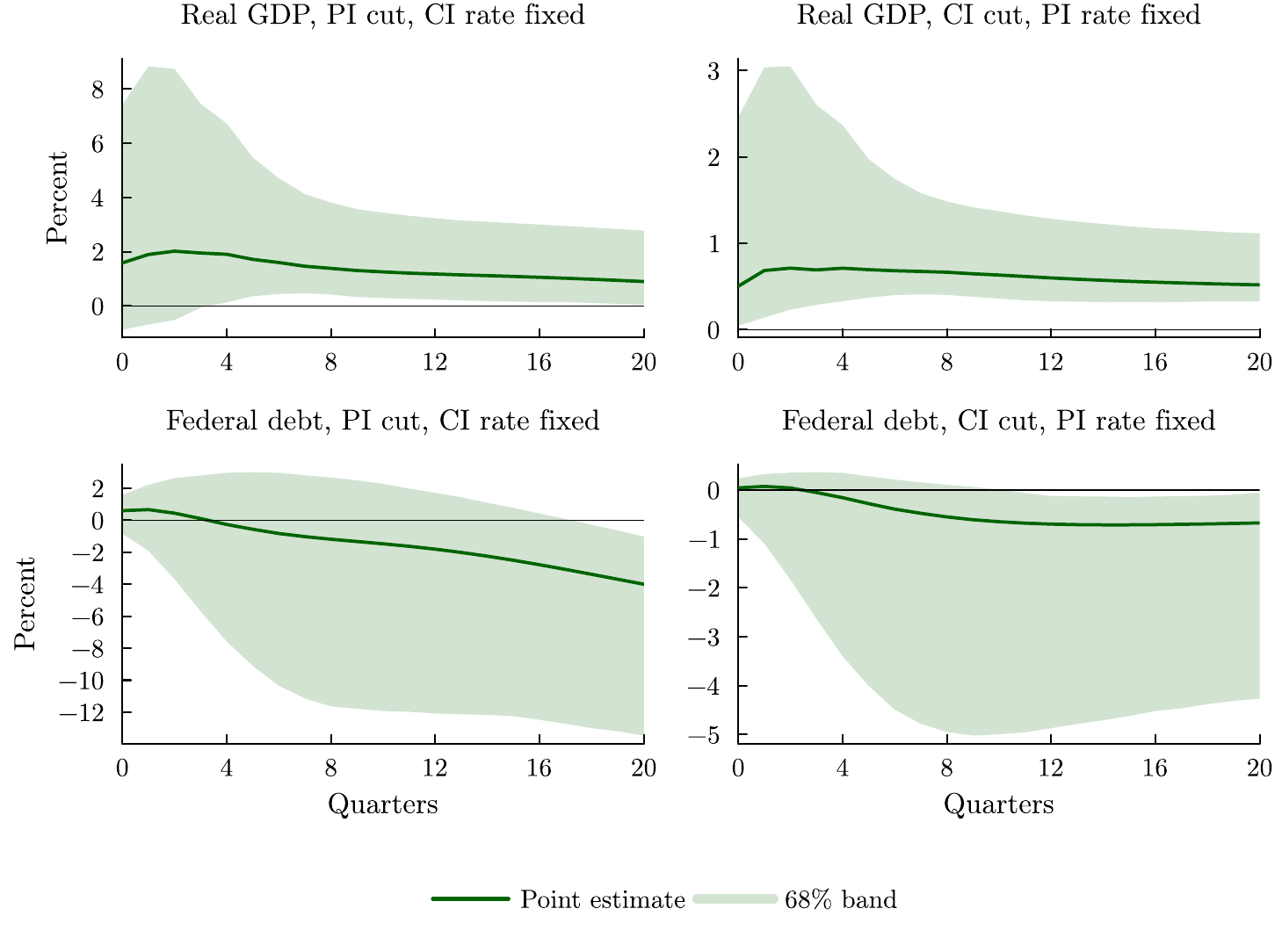}
    \caption{Estimated responses of real GDP and federal debt, in percent, to a one-point cut in the PI rate (left) and the CI rate (right), holding the other rate fixed on impact. Shading gives pointwise $68\%$ Hall intervals.}
    \label{fig:joint_paths}
\end{figure}

In Figure~\ref{fig:joint_paths} we hold the other tax rate fixed on impact only. For a PI cut the estimated increase in GDP is $1.59$ percent on impact and $2.02$ percent after two quarters. The pointwise $68\%$ bootstrap band includes zero for the first four quarters. These bands, unlike the confidence sets in Figure~\ref{fig:ar_set}, rely on the usual strong-instrument approximation.

\clearpage
\section{The Stock--Watson Application}\label{oa:SW}

We use the series $F_1,\ldots,F_6$ in the replication files of \citet{StockWatson:2012}. These are innovations from a VAR with four lags for six principal components extracted from a panel of $200$ U.S.\ macroeconomic series. We do not reestimate the factors or the VAR. The labels in Table~\ref{tab:sw2012_shocks} refer to the shocks the proxies are intended to measure. They do not refer to individual principal components.

\begin{table}[htbp]
\centering\singlespacing
\caption{The Six Proxy Blocks in the Stock--Watson Application}\label{tab:sw2012_shocks}
\begin{tabularx}{\linewidth}{@{}l>{\raggedright\arraybackslash}X@{}}
\toprule
Block & Proxy and source\\
\midrule
Oil & Percentage by which the price of oil exceeds its highest value over the previous three years \citep{hamilton2003oil}.\\
 & OPEC production shortfalls due to wars and civil strife \citep{kilian2008exogenous}.\\
 & Residual from a regression of adjusted gasoline prices on lagged macroeconomic variables \citep{ramey2011oil}.\\
\midrule
Monetary policy & Residual from a regression of intended changes in the federal funds rate on internal Federal Reserve forecasts \citep{RomerRomer:2004}.\\
 & Innovation to the monetary policy rule in the DSGE model of \citet{smets2007shocks}.\\
 & Monetary policy shock from a VAR with constant coefficients and changes in shock variances \citep{sims2006were}.\\
 & The target factor measuring surprises in the target federal funds rate \citep{GurkaynakSackSwanson:2005}.\\
\midrule
Productivity & Total factor productivity adjusted for factor utilization \citep{basu2006technology}.\\
 & Productivity shock in the DSGE model of \citet{smets2007shocks}.\\
\midrule
Uncertainty & Residual from an AR(2) model for the VIX \citep{bloom2009}.\\
 & Innovation in the common component of the economic policy uncertainty index \citep{baker2016measuring}.\\
\midrule
Liquidity and & Excess bond premium, net of predictable default risk \citep{gilchrist2012}.\\
financial risk & TED spread, the difference between three-month LIBOR and the three-month Treasury bill rate.\\
 & Unpredictable component of changes in bank lending standards \citep{bassett2014changes}.\\
\midrule
Fiscal policy & News about federal spending \citep{ramey2011fiscal}.\\
 & Excess returns on the stocks of military contractors \citep{fisherandpeters2010}.\\
 & Tax changes relative to GDP \citep{romerandromertax}.\\
\bottomrule
\end{tabularx}
\par\smallskip
\begin{minipage}{\linewidth}\footnotesize
\emph{Notes.} We group the $17$ proxies of \citet{StockWatson:2012} by their intended target. The first proxy listed in each block determines the sign of its composite instrument (Assumption~2).
\end{minipage}
\end{table}

The data span 1959:Q1 to 2011:Q2. The six innovations are available from 1960:Q3, and the proxies cover different subsamples. For example, the four monetary policy proxies are jointly observed only from 1990:Q1 to 1996:Q4. For each block we use the common sample of the proxies in that block and the six innovations to compute the canonical correlations in Table~\ref{tab:rank_tests}.

For the decomposition of the six blocks we instead estimate each covariance using all quarters in which the two series are observed, subtracting the means over those quarters. We use these covariances to construct the six composite instruments and to estimate $S$. In particular, $\hat\alpha_i^2$ and $\hat\lambda_{i,1}$ in Table~\ref{tab:rank_tests} need not be based on the same observations.

Table~\ref{tab:sw_robust} shows how the two ways of estimating the covariances affect $\mathcal J_i$. For liquidity and financial risk the statistic falls from $23.91$ to $13.52$ when we use pairwise covariances. For uncertainty it increases from $27.79$ to $34.92$. The last four columns give the $p$-values of the projected rank statistic in Section~\ref{sec:rankdiagnostic}. For liquidity and financial risk these range from $0.282$ to less than $0.001$. As shown in Table~\ref{tab:mc_hac}, this statistic can reject much too often, even with independent observations.

\begin{table}[!htbp]
    \caption{Construction and Robustness of the Rank Diagnostics}
    \label{tab:sw_robust}
    \centering
    \setlength{\tabcolsep}{4.5pt}
    \begin{tabular*}{\textwidth}{@{\extracolsep{\fill}}l c cc cccc@{}}
        \toprule
        & & \multicolumn{2}{c}{$\mathcal{J}_i$} & \multicolumn{4}{c}{$p_{\mathrm{HAC}}$, Bartlett bandwidth} \\
        \cmidrule(lr){3-4}\cmidrule(lr){5-8}
        Shock category & $T_i$ & Block-complete & Pairwise & $0$ & $2$ & $4$ & $8$ \\
        \midrule
        Oil                  & 135 & 15.14 & 10.63 & 0.246 & 0.234 & 0.236 & 0.125 \\
        Monetary             & 28 & 20.64 & 15.04 & 0.103 & $<0.001$ & $<0.001$ & $<0.001$ \\
        Productivity         & 178 & 13.44 & 12.45 & 0.143 & 0.205 & 0.229 & 0.297 \\
        Uncertainty          & 104 & 27.79 & 34.92 & $<0.001$ & $<0.001$ & $<0.001$ & $<0.001$ \\
        Liquidity/Financial  & 75 & 23.91 & 13.52 & 0.282 & 0.039 & 0.009 & $<0.001$ \\
        Fiscal               & 190 &  4.52 &  3.02 & 0.493 & 0.371 & 0.187 & 0.011 \\
        \bottomrule
    \end{tabular*}
    \begin{minipage}{\textwidth}
    \vspace{0.5em}
    \footnotesize\textit{Notes:} $\mathcal{J}_i$ is the statistic~(\ref{eq:J_trace}) computed from the block-complete sample and from pairwise-complete second moments, both using $T_i$ as the multiplier. $p_{\mathrm{HAC}}$ is the $p$-value of the projected rank statistic with a Bartlett covariance estimator and the stated bandwidth, referred to $\chi^2_{(k_i-1)(n-1)}$. Table~\ref{tab:mc_hac} reports its simulated size.
    \end{minipage}
\end{table}

With the pairwise-complete second moments, the symmetric decomposition of Theorem~\ref{thm:ProxyOasisLeakage} applied to the full six-block system gives
{\small
\[
\hat S=\left[\begin{array}{rrrrrr}
1 & 0.116 & -0.324 & -0.457 & -0.219 & 0.104 \\
0.116 & 1 & 0.218 & 0.023 & -0.175 & 0.413 \\
-0.324 & 0.218 & 1 & -0.007 & 0.043 & 0.201 \\
-0.457 & 0.023 & -0.007 & 1 & 0.661 & -0.071 \\
-0.219 & -0.175 & 0.043 & 0.661 & 1 & 0.087 \\
0.104 & 0.413 & 0.201 & -0.071 & 0.087 & 1 \\
\end{array}\right],
\]
}
where the ordering is that of Table~\ref{tab:sw2012_shocks}. The largest off-diagonal entry, $0.661$, is for uncertainty and liquidity and financial risk.

Two qualifications apply to this calculation. First, we reject proportionality for the uncertainty block, and the decomposition uses all six blocks. Second, pairwise covariances need not form a positive semidefinite matrix, and the sampling scheme is outside the scope of the results in Online Appendix~\ref{oa:asymptotics}. We therefore report the decomposition only as a description of the sample moments. A structural interpretation would also require the invertibility condition discussed in Section~\ref{sec:invertibility}.

\section{Monte Carlo Evidence on the Rank Diagnostic}\label{oa:MC}

We consider a block of $k_i$ proxies for the first of six structural shocks. Let $\varepsilon_t=Pu_t$, where $P$ is a fixed nonsingular matrix with unit diagonal and off-diagonal elements between $0.1$ and $0.3$. The canonical correlations are invariant to the choice of nonsingular $P$. As in Section~\ref{sec:SW2012emprical}, we treat the innovations as observed.

Under the rank-one hypothesis we generate the proxies from
\[
Z_t=\boldsymbol{\phi}(u_{1t}+0.4u_{2t})+\sigma_\eta\eta_t,
\qquad
\phi_j=1-0.4\frac{j-1}{k_i-1},\quad j=1,\ldots,k_i.
\]
For $q=\boldsymbol{\phi}^\prime\boldsymbol{\phi}$ the signal strength is $\alpha_i^2=q/(\sigma_\eta^2+1.16q)$. Hence we set $\sigma_\eta^2=q(1/\alpha_i^2-1.16)$ for each choice of $k_i$ and $\alpha_i^2$. Under the alternative we add $1.2u_{2t}$ to the last proxy, leaving the other coefficients and $\sigma_\eta$ unchanged. The matrix of covariances between the proxies and the innovations then has rank two.

Let $\tilde u_t$ and $\tilde\eta_t$ be independent sequences of i.i.d.\ standard normal vectors of dimensions $6$ and $k_i$, respectively. In the first design $u_t=\tilde u_t$ and $\eta_t=\tilde\eta_t$. In the two other designs we set
\[
u_t=\sqrt{h_t}\tilde u_t,\qquad
h_t=0.10+0.85h_{t-1}+0.05h_{t-1}\tilde u_{1,t-1}^2.
\]
We initialize $h_t$ at its unconditional mean of one and discard the first $500$ observations. In the GARCH design $\eta_t=\tilde\eta_t$, whereas in the shared volatility design $\eta_t=\sqrt{h_t}\tilde\eta_t$. In the latter case even those linear combinations of the proxies that contain only measurement error share the volatility of the shocks.

\begin{table}[!htbp]
    \caption{Size and Power of the Rank Diagnostic Under Its $\chi^2$ Reference (Nominal $5\%$)}
    \label{tab:mc_ranktest}
    \centering
    \setlength{\tabcolsep}{4.5pt}
    \begin{tabular*}{\textwidth}{@{\extracolsep{\fill}}l ccc ccc ccc@{}}
        \toprule
        & & & & \multicolumn{3}{c}{Size (rank one)} & \multicolumn{3}{c}{Power (rank two)} \\
        \cmidrule(lr){5-7} \cmidrule(lr){8-10}
        Design & $k_i$ & $T_i$ & $\alpha_i^2$ & i.i.d. & GARCH & shared & i.i.d. & GARCH & shared \\
        \midrule
        \multicolumn{10}{@{}l}{\textit{A. Calibrated to the six Stock--Watson blocks}} \\
        Oil             & 3 & 135 & 0.198 & 0.061 & 0.055 & 0.051 & 0.575 & 0.577 & 0.574 \\
        Monetary        & 4 & 28 & 0.445 & 0.164 & 0.141 & 0.165 & 0.451 & 0.446 & 0.419 \\
        Productivity    & 2 & 178 & 0.237 & 0.043 & 0.053 & 0.056 & 0.939 & 0.927 & 0.938 \\
        Uncertainty     & 2 & 104 & 0.364 & 0.044 & 0.068 & 0.057 & 0.954 & 0.945 & 0.954 \\
        Liq./Financial  & 3 & 75 & 0.320 & 0.075 & 0.060 & 0.069 & 0.607 & 0.596 & 0.621 \\
        Fiscal          & 3 & 190 & 0.041 & 0.022 & 0.021 & 0.023 & 0.082 & 0.094 & 0.101 \\
        \addlinespace
        \multicolumn{10}{@{}l}{\textit{B. Block dimension at fixed sample size and signal strength}} \\
                        & 2 & 210 & 0.300 & 0.058 & 0.051 & 0.052 & 0.996 & 0.997 & 0.997 \\
                        & 2 & 210 & 0.050 & 0.033 & 0.025 & 0.026 & 0.232 & 0.235 & 0.242 \\
                        & 3 & 210 & 0.300 & 0.052 & 0.065 & 0.056 & 0.975 & 0.970 & 0.975 \\
                        & 3 & 210 & 0.050 & 0.022 & 0.032 & 0.032 & 0.145 & 0.141 & 0.140 \\
                        & 4 & 210 & 0.300 & 0.043 & 0.057 & 0.062 & 0.932 & 0.928 & 0.951 \\
                        & 4 & 210 & 0.050 & 0.025 & 0.025 & 0.034 & 0.103 & 0.088 & 0.106 \\
        \bottomrule
    \end{tabular*}
    \begin{minipage}{\textwidth}
    \vspace{0.5em}
    \footnotesize\textit{Notes:} Rejection rates over $2{,}000$ replications with $n=6$ innovations, using the $\chi^2_{(k_i-1)(n-1)}$ reference for the statistic~(\ref{eq:J_trace}). In panel A, $k_i$, $T_i$, and $\alpha_i^2$ are those of the corresponding block in Table~\ref{tab:rank_tests}. In panel B, $T=210$. The signal strengths are those under the rank-one null. In the GARCH design the six shocks share a volatility factor, which in the shared design also scales the measurement errors. Rejection rates with the Bartlett-type multiplier are stored in \texttt{mc\_result.json} in the replication package.
    \end{minipage}
\end{table}

Table~\ref{tab:mc_ranktest} gives rejection frequencies for~(\ref{eq:J_trace}) at the nominal $5\%$ level. With $2{,}000$ replications the Monte Carlo standard error of a rejection frequency of $5\%$ is about half a percentage point. In panel~A we take $k_i$, $T_i$, and $\alpha_i^2$ from Table~\ref{tab:rank_tests}. This does not match the leading squared canonical correlation. For instance, for uncertainty it is $1.16\times0.364\simeq0.42$ under the simulated null, compared with $0.736$ in the sample.

For uncertainty the rejection frequencies range from $4.4\%$ to $6.8\%$ under the null and from $94.5\%$ to $95.4\%$ under the alternative. For liquidity and financial risk the corresponding ranges are $6.0$ to $7.5$ percent and $59.6$ to $62.1$ percent. The largest departures from the nominal level occur for monetary policy. With only $28$ observations, the statistic rejects in $14.1$ to $16.5$ percent of the replications under the null. The Bartlett adjustment reduces this range to $2.4$ to $3.6$ percent, but also reduces power to between $14$ and $16$ percent.

For fiscal policy, where the signal is weak, the rejection frequency is below $2.4\%$ under the null and at most $10.1\%$ under the alternative. Panel~B illustrates the effect of signal strength for a fixed sample size. With three proxies and i.i.d.\ observations, for example, reducing $\alpha_i^2$ from $0.30$ to $0.05$ reduces power from $0.975$ to $0.145$.

Table~\ref{tab:mc_hac} compares the two versions of the trace statistic with the projected rank statistic for the i.i.d.\ designs in panel~A. Since the observations are independent, a bandwidth of zero suffices to estimate the long-run covariance matrix. Increasing the bandwidth raises the rejection frequency under the null in every design. At a bandwidth of four quarters it is $12.6\%$ for uncertainty and $41.9\%$ for liquidity and financial risk. For monetary policy it is $73.4\%$ even with a bandwidth of zero.

\begin{table}[!htbp]
    \caption{Size of the Rank Statistics Under the Rank-One Null (Nominal $5\%$)}
    \label{tab:mc_hac}
    \centering
    \setlength{\tabcolsep}{4.5pt}
    \begin{tabular*}{\textwidth}{@{\extracolsep{\fill}}l cc cc ccc cc@{}}
        \toprule
        & & & \multicolumn{2}{c}{$\mathcal{J}_i$} & \multicolumn{3}{c}{HAC, bandwidth} & \multicolumn{2}{c}{$p$, HAC, $4$ lags} \\
        \cmidrule(lr){4-5}\cmidrule(lr){6-8}\cmidrule(lr){9-10}
        Design & $k_i$ & $T_i$ & $\chi^2$ & Bartlett & $0$ & $4$ & $8$ & Asympt. & Simul. \\
        \midrule
        Oil             & 3 & 135 & 0.061 & 0.051 & 0.086 & 0.228 & 0.424 & 0.236 & 0.501 \\
        Monetary        & 4 & 28 & 0.164 & 0.030 & 0.734 & 0.997 & 1.000 & $<0.001$ & 0.856 \\
        Productivity    & 2 & 178 & 0.043 & 0.038 & 0.051 & 0.086 & 0.128 & 0.229 & 0.302 \\
        Uncertainty     & 2 & 104 & 0.044 & 0.033 & 0.045 & 0.126 & 0.222 & $<0.001$ & 0.005 \\
        Liq./Financial  & 3 & 75 & 0.075 & 0.051 & 0.134 & 0.419 & 0.721 & 0.009 & 0.268 \\
        Fiscal          & 3 & 190 & 0.022 & 0.016 & 0.033 & 0.099 & 0.197 & 0.187 & 0.258 \\
        \bottomrule
    \end{tabular*}
    \begin{minipage}{\textwidth}
    \vspace{0.5em}
    \footnotesize\textit{Notes:} Rejection rates at the nominal $5\%$ level over $2{,}000$ replications of the i.i.d.\ designs of Panel A of Table~\ref{tab:mc_ranktest}, under the rank-one null. $\mathcal{J}_i$ is the trace statistic~(\ref{eq:J_trace}) with the $\chi^2$ reference and with the Bartlett-type multiplier. ``HAC'' is the projected rank statistic of Section~\ref{sec:ranktest} with a Bartlett covariance estimator and the stated bandwidth, referred to $\chi^2_{(k_i-1)(n-1)}$. The last two columns give the $p$-value of the observed HAC statistic with four lags in Table~\ref{tab:sw_robust} from the $\chi^2$ reference and as the share of simulated null statistics that exceed it. The simulated $p$-values describe these designs and are not a general correction.
    \end{minipage}
\end{table}

For liquidity and financial risk the projected statistic computed from the data has an asymptotic $p$-value of $0.009$ at a bandwidth of four quarters. Yet $26.8\%$ of the simulated statistics exceed the observed value under the null, compared with $0.5\%$ for uncertainty. These comparisons depend on the particular designs and do not provide a general correction to the $p$-values.

\end{document}